\documentclass[linenumbers,trackchanges,twocolumn]{openjournal}

\usepackage[T1]{fontenc}
\usepackage{newtxtext,newtxmath}
\usepackage{xcolor}
\usepackage{textgreek}
\usepackage[utf8]{inputenc}
\usepackage[english]{babel}

\usepackage{color,colortbl}
\definecolor{linkcolor}{rgb}{0.0,0.3,0.5}
\usepackage{tensind}
\tensordelimiter{?}
\DeclareGraphicsExtensions{.bmp,.png,.jpg,.pdf}
\usepackage{verbatim}
\usepackage[normalem]{ulem}
\usepackage{soul}
\usepackage{amsmath}
\usepackage{booktabs}
\usepackage{float}
\usepackage{orcidlink}

\usepackage{hyperref}
\hypersetup{
    unicode,
    colorlinks=true,
    linkcolor=linkcolor,
    citecolor=linkcolor,
    filecolor=linkcolor,
    urlcolor=linkcolor,
}

\usepackage{lineno}
\newcommand{\diff}{\mathrm{d}}

\newcommand{\msun}{\mbox{$M_{\odot}$}}

\newcommand{\sigr}{\ensuremath{\,\sigma_r}}

\newcommand{\kms}{\ensuremath{\,\mathrm{km\ s}^{-1}}}

\newcommand{\nimble}{\textit{NIMBLE}}
\newcommand{\nimA}{\textit{NIMBLE-A}}
\newcommand{\nimB}{\textit{NIMBLE-B}}
\newcommand{\sigt}{\sigma_{\rm Tan}}
\newcommand{\menc}{M_{\rm enc}}
\newcommand{\mtwo}{M_{\ensuremath{\mathrm{200c}}}}

\newcommand{\CHECK}[1]{\textcolor{black}{#1}}

\shorttitle{NIMBLE Mass profile of the Milky Way from DESI DR2 halo Stars}
\shortauthors{M. Valluri \& DESI Collaboration}
\begin{document}

\title{Non-parametric Spherical Jeans Estimate of the Mass profile of the Milky Way from DESI DR2 halo Stars with \nimble}

\def\andname{}

\author{
\vspace{-1.1cm}
M.~Valluri\orcidlink{0000-0002-6257-2341}\altaffilmark{1},
T.~M.~Callingham\orcidlink{0000-0003-4952-1299}\altaffilmark{2},
N.~Rehemtulla\orcidlink{0000-0002-5683-2389}\altaffilmark{3,4,5},
A.~H.~Riley\orcidlink{0000-0001-5805-5766}\altaffilmark{6,7},
S.~E.~Koposov\orcidlink{0000-0003-2644-135X}\altaffilmark{2,8},
J.~Najita\orcidlink{0000-0002-5758-150X}\altaffilmark{9},
G.~E.~Medina\orcidlink{0000-0003-0105-9576}\altaffilmark{10,11,12},
J.~Aguilar\altaffilmark{13},
S.~Ahlen\orcidlink{0000-0001-6098-7247}\altaffilmark{14},
E.~Armengaud\orcidlink{0000-0001-7600-5148}\altaffilmark{15},
E.~Bell\altaffilmark{1,16},
F.~Beutler\orcidlink{0000-0003-0467-5438}\altaffilmark{2},
D.~Bianchi\orcidlink{0000-0001-9712-0006}\altaffilmark{17,18},
D.~Brooks\altaffilmark{19},
A.~Bystr\"om\orcidlink{0000-0002-5689-8791}\altaffilmark{2},
R.~Canning\altaffilmark{20},
A.~Carnero Rosell\orcidlink{0000-0003-3044-5150}\altaffilmark{21,22},
T.~Claybaugh\altaffilmark{13},
A.~P.~Cooper\orcidlink{0000-0001-8274-158X}\altaffilmark{23},
A.~de la Macorra\orcidlink{0000-0002-1769-1640}\altaffilmark{24},
Arjun~Dey\orcidlink{0000-0002-4928-4003}\altaffilmark{9},
P.~Doel\altaffilmark{19},
J.~E.~Forero-Romero\orcidlink{0000-0002-2890-3725}\altaffilmark{25,26},
E.~Gazta\~naga\orcidlink{0000-0001-9632-0815}\altaffilmark{27,20,28},
G.~Gutierrez\altaffilmark{29},
Oleg~Y.~Gnedin\orcidlink{0000-0001-9852-9954}\altaffilmark{1,16},
M.~Ishak\orcidlink{0000-0002-6024-466X}\altaffilmark{30},
A.~Kremin\orcidlink{0000-0001-6356-7424}\altaffilmark{13},
M.~Landriau\orcidlink{0000-0003-1838-8528}\altaffilmark{13},
L.~Le~Guillou\orcidlink{0000-0001-7178-8868}\altaffilmark{31},
M.~Manera\orcidlink{0000-0003-4962-8934}\altaffilmark{32,33},
A.~Meisner\orcidlink{0000-0002-1125-7384}\altaffilmark{9},
R.~Miquel\orcidlink{0000-0002-6610-4836}\altaffilmark{34,33},
S.~Nadathur\orcidlink{0000-0001-9070-3102}\altaffilmark{20},
E.~Paillas\orcidlink{0000-0002-4637-2868}\altaffilmark{35},
W.~J.~Percival\orcidlink{0000-0002-0644-5727}\altaffilmark{36,37,38},
F.~Prada\orcidlink{0000-0001-7145-8674}\altaffilmark{39},
I.~P\'erez-R\`afols\orcidlink{0000-0001-6979-0125}\altaffilmark{40},
C.~Ravoux\orcidlink{0000-0002-3500-6635}\altaffilmark{41},
G.~Rossi\altaffilmark{42},
R.~Ruggeri\orcidlink{0000-0002-0394-0896}\altaffilmark{43},
L.~Samushia\orcidlink{0000-0002-1609-5687}\altaffilmark{44,45},
E.~Sanchez\orcidlink{0000-0002-9646-8198}\altaffilmark{46},
C.~Saulder\orcidlink{0000-0002-0408-5633}\altaffilmark{47},
D.~Schlegel\altaffilmark{13},
M.~Schubnell\altaffilmark{48,16},
J.~Silber\orcidlink{0000-0002-3461-0320}\altaffilmark{13},
M.~Siudek\orcidlink{0000-0002-2949-2155}\altaffilmark{28,22},
G.~Tarl\'{e}\orcidlink{0000-0003-1704-0781}\altaffilmark{16},
W.~Wang\altaffilmark{49},
and B.~A.~Weaver\altaffilmark{9}
\vspace{1em}
\\ (DESI Collaboration)\\
\affiliation{The authors' affiliations are listed in Appendix~\ref{app:affiliations}.}
\vspace{1em}
}

\affiliation{The authors' affiliations are listed in Appendix~\ref{app:affiliations}.}

\begin{abstract}
We present new measurements of the Milky Way (MW) mass profile using two implementations of the non-parametric spherical Jeans modelling method, \nimble{}. We use more than 4,300 RR Lyrae (RRL) and 4500 blue horizontal branch (BHB) stars out to a Galactocentric radius of 80~kpc from the first three years of the Dark Energy Spectroscopic Instrument (DESI) MW survey, the largest homogeneously acquired 6D samples to date. Both implementations infer radial and tangential velocity dispersion profiles while accounting for observational uncertainties. \nimble-A simultaneously reconstructs the tracer density profile, while \nimble-B adopts externally determined density profiles and models velocity outliers with a mixture model. We validate both methods using 24 DESI-like mock catalogues for each tracer, constructed from six simulated Milky Way analogues from the Auriga project. Both yield slightly biased ($<7$\%) enclosed-mass estimates with $\sim10$\% scatter at 80~kpc. For the MW, both methods and tracers yield radially anisotropic velocity distributions ($0.54\lesssim\beta\lesssim0.85$), consistent with  cosmological simulations. Combining both methods and tracers, we obtain $M(<80 {\rm kpc})=6.41^{+0.59}_{-0.53}\times10^{11}\,\msun$ and
a virial mass $\mtwo=1.49^{+0.35}_{-0.30}\times10^{12}\,\msun$.
While these estimates are consistent with recent measurements, our mock-halo validation shows that even closely related dynamical methods can yield different mass estimates for the same halo viewed from different positions, with differences both between methods and between tracers, emphasizing the need to robustly quantify the effects of spatial asymmetry and `disequilibrium'. This work is part of a wider DESI DR2  effort to estimate the mass of the Milky Way constraining systematic effects from the use of different samples and methodologies.
\end{abstract}

\keywords{
%\uat{Galaxies}{573} --- 
{Milky Way Galaxy }{(1054)} --- 
{Milky Way dark matter halo }{ (1049)} --- 
{Milky Way dynamics}{ (1051)} --- 
{Milky Way mass}{ (1058)} --- 
{Milky Way stellar halo}{ (1060)} ---
{Horizontal branch stars}{ (746)} ---
{RR Lyrae variable stars}{ (1410)}
}


\section{Introduction}
\label{sec:intro}

The mass of the Milky Way (MW) is a fundamental quantity for understanding galaxy formation and the connection between dark matter and baryonic physics. In the $\Lambda$CDM cosmological paradigm, the halo mass correlates with many galaxy properties including stellar mass, metallicity, number of satellites,
efficiency of stellar and AGN feedback. A reliable MW mass is therefore necessary to place our Galaxy in a cosmological context,
allowing us to ask how unusual (or not) the MW is in $\Lambda$CDM.
This includes assessing the ``missing satellites problem'' \citep{Moore:1999, Klypin:1999}  and the ``too big to fail problem'' \citep{Boylan-Kolchin:2012}. For reviews see \citet[]{Bullock_Boylan:2017ARA&A,Sales:2022}.

The MW mass profile also determines the Galactic potential and hence the orbital and dynamical evolution of its satellites \citep{DSouza_Bell:2022}.
This includes the orbit of the Sagittarius dwarf,
directly affecting its likely influence on the MW disk \citep{laporte_18},
as well as the orbital history of the LMC % don't add Large Magellanic Cloud in front of this. New AAS policy https://journals.aas.org/aas-style-guide/acronyms.
A relatively low MW mass favors a first infall of the LMC \citep[e.g.,][]{Besla:2007},
whereas a mass $\gtrsim1.5\times10^{12}\msun$ could allow multiple pericentric passages during the past 6~Gyr \citep[e.g.,][]{Murai:1980,Patel:2020,Vasiliev:2024}.
Despite its importance, recent MW mass estimates span roughly $0.5$--$2\times10^{12}\msun$ \citep{bland_hawthorn_gerhard_16,wang_20,Bobylev2023,Hunt_Vasiliev:2025}, leaving substantial uncertainty regarding the Galaxy's place in the cosmological context and accretion history \citep{Evans:2020}.

The rapid growth of high-quality phase-space data provides an opportunity to reduce this uncertainty.
Proper motions from the European Space Agency's {\it Gaia} mission \citep{perryman_etal_01,lindegren_etal_16,gaia_brown_16,gaia_brown_18},
combined with spectroscopy from surveys including RAVE \citep{steinmetz_etal_06},
SDSS \citep{sdss,beers_etal_06}, LAMOST \citep{LAMOST}, and DESI
\citep{DESI:2016a,DESI:2016b,DESI_Instr_Overview2022,Cooper:2023},
have greatly expanded samples of halo stars with 6D phase-space information.

DESI data are already transforming studies of the stellar halo's density and velocity profiles \citep{SongtingLi:2026_dens,SongtingLi:2026_vel}, 
its substructure \citep{Kim:2025,Kizhuprakkat:2026},  
the impact of the LMC on the Milky Way's stellar halo \citep{Bystrom:2025}, spiral arms at the Galactic anticenter \citep{Lambert:2026},  Local Group satellites \citep{Yang:2025, Ding:2025},
stellar streams \citep{Valluri:2025, Aganze:2025, Nasser:2026,Palau:2026, Jarvis:2026, Bystrom:2026},
and the accretion history of M31 \citep{Dey:2023}.

Particularly valuable for probing the outer MW halo are RR Lyrae (RRL) and blue horizontal branch (BHB) stars, whose luminosities permit accurate distance estimates at large radii.  DESI Data Release 1 (DESI-DR1) included value added catalogs for BHB \citep{Bystrom:2025} and  RRL \citep{Medina:2025a} and the latter work includes a mass profile for the Milky Way based on a smaller sample. DESI Data Release 2 (DESI DR2; expected in Summer 2027) contains 12,989 BHB and 12,868 RRL stars, the largest homogeneous spectroscopic samples of these tracers assembled to date.

Dynamical modeling of the spatial and kinematic distributions  of halo tracers provides one of the most direct probes of the Galactic gravitational potential. Methods used to infer the MW mass, including virial estimators \citep{Evans:2003,Watkins2010,Watkins:2018},
spherical and axisymmetric Jeans modeling \citep[e.g.,][]{Gnedin:2010,   Loebman:2014, Kafle:2018, Wang:2018,Wegg:2019, Nitschai:2021, Bird:2022},
escape-velocity methods \citep{Smith2007,Piffl2014,Deason:2019},
and parametric distribution-function fitting \citep{McMillan2013, Deason:2021, Hattori:2021, Eadie:2015, Shen:2022, Medina:2025_DR1mass}.
Modern implementations often use forward modeling to account for observational uncertainties and selection effects and infer model parameters within a Bayesian framework. Although parametric methods can be robust, they may introduce biases when the adopted functional forms do not accurately represent the halo.

More recently, non-parametric distribution-function reconstruction methods have been developed \citep{Han_opdf1_2016, Han_opdf2_2016, An:2021, Green:2023, LiZhaozhou:2024, BeS:2025, Zhou:2026empdf}, although several still adopt parametric forms for some quantities,
such as the mass profile of the dark matter (DM) halo.

Despite increasingly sophisticated distribution-function-based approaches, Jeans modeling \citep{Jeans:1915,BT08} remains attractive because it provides a computationally efficient  and physically interpretable connection between observable quantities,
namely the tracer density and velocity dispersion profiles,
and the underlying gravitational potential.
To reduce its dependence on assumed functional forms,
\citet{Rehemtulla:2022} introduced the Non-parametrIc jeans Modeling with B-spLinEs
(\nimble)\footnote{\url{https://github.com/nabeelre/NIMBLE}} framework.
Rather than adopting analytic forms for the tracer density and velocity moments,
\nimble\ reconstructs these profiles from the data using spline representations constrained
through Bayesian forward modeling.
The inferred tracer density and radial and tangential velocity dispersions are then
used with the spherical Jeans equation to obtain the enclosed mass profile.
In this work, we will apply updated implementations,
\nimA{} and \nimB{}, to DESI DR2 RRL and BHB samples to derive the MW mass profile out to 80~kpc.

A major challenge for all such mass measurements is determining how accurately dynamical methods recover the total mass from the kinematics of tracers in a realistic, non-equilibrium stellar halo.
The spread among estimates in the literature
is often larger than the reported statistical uncertainties,
likely reflecting the systematic errors driven by their assumptions.
In addition to observational uncertainties, selection effects,
and the limited number of distant tracers,
unmixed phase-space substructure such as the Virgo Overdensity \citep[e.g.,][]{Vivas:2001,Newberg:2002,Newberg:2007},
perturbations from massive satellites such as the LMC,
and departures from spherical symmetry and equilibrium can bias mass estimates \citep{Erkal:2020}. % 

To have a realistic assessment of the accuracy of estimates and their uncertainties, it is important to test on mock datasets.
Some works have used idealized equilibrium or cosmological mock datasets \citep[e.g.,][]{Sanderson:2015,WentingWang:2015,Han:2016,Green:2023,BeS:2025},
but these  do not simultaneously reproduce realistic survey selection and observational uncertainties.

We therefore validate both implementations of \nimble\ using realistic mock catalogs constructed from six MW analogues from the Auriga cosmological magneto-hydrodynamical simulations \citep{Grand:2017}.
These are based on the AuriGaia mocks \citep{Grand:2018},
adapted to the DESI stellar survey as the AuriDESI catalogs by \citet{Kizhuprakkat:2024},
and further tailored to reproduce the DESI DR2 RRL and BHB samples used here \citep[see][]{Riley:2026auridesi}.
The mocks incorporate the DESI footprint, observational uncertainties, magnitude limits,
survey completeness, and the non-equilibrium structures naturally present in cosmological halos.
They therefore allow us to quantify systematic differences between methods, tracers,
and viewing directions under substantially more realistic conditions than idealized tests.

This paper is a part of the DESI DR2 Key Project to measure the mass of the MW. A companion paper describes the mock catalogs \citep{Riley:2026auridesi} while
two additional papers \citep{Medina:2026gme, Zhou:2026empdf} apply independent dynamical modeling methods to the same DESI DR2 BHB and RRL samples and validate them against the same mocks.
An overview of the Key Project and a joint MW mass estimate based on all four methods
(counting \nimA{} and \nimB{} separately)
and both tracer populations are presented in \cite{DESI:2026mwmass}.

This paper is organized as follows. Section~\ref{sec:data} describes the DESI RRL and BHB samples and the AuriDESI mock catalogs. Section~\ref{sec:method} introduces the two updated \nimble\ implementations. Section~\ref{sec:validation} presents their validation on the AuriDESI mocks, and Section~\ref{sec:results_desiloa} presents the results of the application of both methods to DESI RRL and BHB samples. We discuss and summarize our results in Section~\ref{sec:conclude}.
% Detailed descriptions of \nimble-A and -B are given in Appendices~\ref{app:method_nimbleA} and \ref{app:method_nimbleB}.

\section{Data} 
\label{sec:data}

DESI is a highly multiplexed, fiber-fed spectroscopic facility on the Mayall 4-m telescope at Kitt Peak National Observatory \citep{DESI_Instr_Overview2022}. Its 5,000 robotically controlled fibers cover a $\sim3.2^\circ$ diameter field of view and enable simultaneous spectroscopy of thousands of targets \citep{DESI:2016a,Silber:2023aa,DESICorrector_2024,DESI_Fiber_System_2024}, with spectra processed by the DESI reduction pipeline \citep{DESI_Spectroscopic_Pipeline}. The eight-year DESI survey \citep{DESI_Survey_Ops} will cover $\sim17{,}000$ deg$^2$ and obtain spectra for $\sim63$ million galaxies and quasars and millions of MW stars \citep{levi13}. DESI's First Data Release \citep{DESI_DR1_2026} contains spectra of more than 18 million unique targets. Its primary cosmological program uses galaxies and quasars over $0.1<z<4$ to measure the BAO standard ruler with sub-percent precision and constrain the expansion history of the Universe \citep{DESI_DR1_Cosmology_FullShape,DESI_DR2_Cosmology}. DESI's wide-field multiplexing also enables the largest spectroscopic survey of Galactic stars to date. 

The Milky Way Survey (MWS) targets $\sim12$ million stars during the Main Survey \citep{Allende-Prieto:2020,Cooper:2023}, with a comparable number targeted by the MW Backup Program under less favorable observing conditions \citep{Dey:2025}. The MWS is primarily conducted during bright time and shares fibers with other programs, including the Bright Galaxy Survey \citep[BGS;][]{Hahn_2023BGS}. Multiple passes over the survey footprint nevertheless provide spectra for large numbers of stars; DESI DR1 alone contains more than four million unique stars, with stellar parameters and radial velocities presented by \citet{Koposov:2026}. MWS targets are selected from the DESI Legacy Imaging Surveys \citep{Dey:2019} together with \textit{Gaia} astrometry. The Main Survey uses an inclusive selection over $16<r<19$, divided into \texttt{MAIN-BLUE}, \texttt{MAIN-RED}, and \texttt{MAIN-BROAD} samples. Blue Gaia point sources are selected without astrometric cuts, while parallax and proper motion criteria preferentially select distant red giants; details of the targeting are given by \citet{Cooper:2023}.

\subsection{DESI DR2 Blue Horizontal Branch and RR Lyrae Samples}
\label{sec:rrl_bhb}

In addition to the main MWS sample, DESI includes dedicated targeting of rare halo tracers, including BHB and RRL stars \citep{Cooper:2023}. Both are luminous tracers that can be observed beyond $\sim100$~kpc and have well-calibrated luminosities, making them particularly valuable probes of the outer Galaxy. 

BHB candidates are selected photometrically and subsequently confirmed spectroscopically \citep{Cooper:2023,Bystrom:2025}. Their absolute magnitudes and distances are derived from a color-dependent calibration \citep{Belokurov_Koposov:2016}, with typical distance uncertainties of $\sim5.7$\% \citep{Bystrom:2025}. Line-of-sight velocities are measured with the RVSpecfit pipeline \citep{Koposov:2019,Koposov:2024}. Although BHBs are also targeted in other DESI programs, here we restrict the analysis to stars observed in the DESI \texttt{MAIN-BRIGHT}  program of the DESI Primary survey for which the selection function is most straightforward. 

The DESI RRL targets were originally selected primarily from the
\textit{Gaia} DR2 RRL catalog, supplemented at fainter magnitudes by
RRL candidates from Pan-STARRS1 \citep{Sesar:2017,Medina:2025a}.
For the DESI DR2 RRL catalog used here, the DESI observations are
crossmatched with the \textit{Gaia} DR3 RRL catalog of
\citet{Clementini:2023}, which provides updated classifications,
pulsation periods, and ephemerides \citep{Medina:2026gme}.
The resulting catalog contains 12,868 RRL stars observed over 28,410
individual DESI epochs, approximately twice the number available in
DESI DR1. In this work we restrict the sample to targets observed in the DESI \texttt{MAIN-BRIGHT}  program. Distances are obtained from extinction-corrected \textit{Gaia} intensity-averaged $G$-band magnitudes and [Fe/H]-dependent absolute-magnitude relations \citep{Garofalo:2022}, with typical uncertainties of a few percent \citep{Medina:2025a}. Systemic radial velocities are inferred by modeling pulsation-induced velocity variations using DESI spectroscopy and \textit{Gaia} ephemerides \citep{Medina:2025a}.

The probability that a target receives a DESI spectrum varies across the sky due to the survey footprint, tiling, fiber assignment, and observing conditions, with weaker dependence on magnitude and color \citep{Allende-Prieto:2020,Cooper:2023}. The selection functions for BHB and RRL stars are described in detail in the MW Mass Key Project overview paper \citep{DESI:2026mwmass}. For BHBs, the selection probability depends only on sky position $\mathbf{\Omega}$ and is modeled using the DESI DR2 tiling and targeting: $p_{\rm obs}(\mathbf{\Omega})=p_{\rm obs,DESI}(\mathbf{\Omega})$. For RRL, it additionally includes the magnitude-dependent \textit{Gaia} DR2 RRL completeness from \citet{Mateu:2020}\footnote{We use the map {\tt completeness2d.faint.rrab.csv} from \url{https://github.com/cmateu/rrl_completeness}.}, giving $p_{\rm obs}(\mathbf{\Omega},G)=p_{\rm obs,DESI}(\mathbf{\Omega})\cdot p_{\rm obs,Gaia}(\mathbf{\Omega},G)$, where $G$ is the Gaia $G$-band magnitude. These selection probabilities are incorporated into the \nimble-A forward modeling (Section~\ref{sec:method_nimble-A}; Appendix~\ref{app:method_nimbleA}) and may contribute to differences in the recovered tracer-density profiles (Section~\ref{sec:validation}).
 
We remove BHB and RRL stars associated with 15 known dwarf galaxies and  globular clusters, as well as the Sagittarius (Sgr) stream.
Sgr stream stars are identified using the geometric selection of \citet{Bystrom:2025}: stars within $|B|\leq15^\circ$ in the Sgr great-circle coordinate system \citep{Astropy:2022} and within $\pm3\sigma$ of the Sgr distance track measured by \citet{Hernitschek:2017} are excluded.
This cut also removes the Cetus-Palca stream.
Other partially phase-mixed structures, such as the Virgo Overdensity,
are not explicitly removed.
For both tracers we restrict the samples to $16\leq G \leq 20$ and Galactocentric radii $10\leq r \leq 80$~kpc.
These cuts remove  1076 BHBs (1377 RRL) in the Sgr/Cetus-Palca stream,
39 BHBs (31 RRLs) in dwarf galaxies and globular clusters.

Table~\ref{tab:selections} gives details of the additional cuts made by each implementation of \nimble{} and the total numbers of MW stars used by each method.

\begin{table*}
\centering
\caption{Selection cuts and number of DESI RRL and BHB stars used}
\label{tab:selections}
\begin{tabular}{llccl}
\hline
Method & Inclusion criteria & $N_\mathrm{BHB}$ & $N_\mathrm{RRL}$ & Fitted parameters \\
\hline
NIMBLE-A & $10 < r < 80\,\mathrm{kpc}$ & 4628 & 4798 &
B-splines for $\sigma_{v_r}(r)$, $\sigma_{v_{\rm{Tan}}}(r)$, $\nu(r)$ \\
         & $16 < G < 20$ & & & \\
         & $v_\mathrm{tan} < 600\,\mathrm{km\,s^{-1}}$
           for $r > 50\,\mathrm{kpc}$ & & & \\
\hline
NIMBLE-B & $r > 10\,\mathrm{kpc}$ & 4573 & 4371 &
B-splines for $\sigma_{v_r}(r)$, $\sigma_{v_{\rm{Tan}}}(r)$, $\overline{v_r}$, $\overline{v_\phi}$, $\overline{v_\theta}$. \\
         & models velocity outliers (GMM) &   & \\
\hline
\end{tabular}
\end{table*}

\subsection{The AuriDESI Mock Catalog for RRL and BHB Stars }
\label{sec:auridesi}

We validate our methodology using AuriDESI mock catalogs \citep{Kizhuprakkat:2024,Riley:2026auridesi}, designed to reproduce the principal properties of the DESI DR2 MW Mass Key Project samples. Full details of their construction are given by \citet{Riley:2026auridesi}; here we summarize the features relevant to our analysis. 

The mocks are based on six MW-mass halos from the Auriga cosmological zoom-in simulations \citep{Grand:2017,Grand:2024}. The halos (labeled 6, 16, 21, 23, 24, and 27 according to their original IDs in the parent simulation) have virial masses $\mtwo\sim1-2\times10^{12}\msun$
\footnote{$\mtwo$ is the total mass within $r_{\rm 200c}$, where the mean enclosed density is 200 times the critical density of the Universe.}.
The halos span a range of accretion histories and present-day dynamical states.
Each is observed from four solar viewpoints at azimuthal angles of $30^\circ$, $120^\circ$, $210^\circ$, and $300^\circ$ relative to the major axis of the stellar bar in each galaxy, yielding 24 survey realizations and separate RRL and BHB catalogs for each.
This allows us to test sensitivity to viewing geometry, substructure, disequilibrium, stellar tracers and halo assembly history while retaining knowledge of the true mass profiles, tracer density profiles and velocity dispersion profiles. 

Individual mock stars are generated from Auriga star particles using a Chabrier IMF \citep{Chabrier:2003}, PARSEC isochrones \citep{Bressan:2012,Chen:2014,Chen:2015,Tang:2014}, and locally adaptive phase-space sampling \citep{Lowing:2015}. Observed mock catalogs are generated by Monte Carlo sampling these probabilities.

BHB and RRL tracers are selected from the resulting horizontal-branch populations and subjected to DESI-like footprint and magnitude cuts. The mocks also include observational uncertainties matched to the DESI samples, including \textit{Gaia}-like proper motion errors, $\sim5$\% distance uncertainties, and DESI radial-velocity uncertainties appropriate to the BHB and RRL samples.

The mocks retain realistic non-equilibrium structures, with flags identifying stars belonging to bound satellites \citep{Springel:2001} and stellar streams \citep{Riley:2025a,Shipp:2025}. 

A key feature of AuriDESI is its realistic treatment of survey completeness.  As described in Section~\ref{sec:rrl_bhb} the survey completeness is modeled differently for BHB and RRL. Each mock star is assigned a detection probability $p_{\rm obs}$ that represents the survey completeness at its position on the sky (and magnitude for RRL). 

The AuriDESI catalogs therefore provide a stringent validation set that combines realistic selection functions, observational uncertainties, substructure and disequilibrium with known tracer-density, velocity-dispersion, and enclosed-mass profiles. By analyzing six halos from four viewing angles, we quantify both statistical uncertainties and systematic variations associated with selection effects, viewing geometry, and halo assembly history.

\section{\nimble\: Overview and updates   }
\label{sec:method}

The \nimble\ methods use the spherical Jeans equations to model the MW stellar halo;
these relate the enclosed mass profile $M(<r)$ to the tracer density $\nu(r)$ and
the second moments of the velocity distribution
under the assumptions of spherical symmetry and dynamical equilibrium \citep[c.f.,][]{BT08}.
Specifically,
\begin{equation} 
    \label{sph_jeans_eq}
    M(<r) = 
    - \frac{r \, \overline{v_r^2}}{G}
    \left(
          \frac{d \ln \nu}{d \ln r} +
          \frac{d \ln \overline{v_r^2}}{d \ln r} + 
          2\beta 
    \right),
\end{equation}
where the velocity anisotropy is defined as
\begin{equation}
    \beta = 1 - \frac{\overline{v_\theta^2} + \overline{v_\phi^2}}{2\overline{v_r^2}},
    \label{eq:beta}
\end{equation}
where $\overline{v_r^2}$, $\overline{v_\theta^2}$, and $\overline{v_\phi^2}$ denote the second moments of the velocity distribution in spherical polar coordinates. 

The original \nimble\ method \citep{Rehemtulla:2022} used Bayesian forward modeling to reconstruct the intrinsic tracer density $\nu(r)$ and velocity moments $\overline{v_r^2}$ and $\overline{v_{\rm Tan}^2}=(\overline{v_\phi^2}+\overline{v_\theta^2})/2$ non-parametrically as spline functions of $\log r$, while accounting for observational uncertainties and selection effects.
These profiles are then used in Equation~(\ref{sph_jeans_eq}) to infer $M(<r)$.
The original implementation was designed specifically for RRL stars, whose narrow absolute-magnitude distribution simplifies calculation of the survey volume, and adopted a simplified DESI footprint and uniform survey completeness. Here we introduce two updated implementations, \nimble-A and \nimble-B, that accommodate both RRL and BHB stars and more realistic DESI selection functions. They follow the same general framework but differ in several assumptions and capabilities, as described below.

We limit both methods to the $20-80$~kpc radial range.
Below $\sim20$~kpc we find that both implementations perform poorly,
likely due to the assumption of spherical symmetry breaking down in the disk-dominated region and the sample becoming contaminated by disk stars.
Above  $\sim80$~kpc, is beyond our data range, and our nonparametric approach cannot meaningfully constrain the profiles.

\subsection{\nimble-A}
\label{sec:method_nimble-A}

\nimble-A\ follows the original \nimble\ approach of simultaneously fitting Gaussian based velocity distributions and the tracer number density. Instead of assuming a fixed absolute magnitude and distance-modulus uncertainty as in \citet{Rehemtulla:2022}, \nimA{} uses the catalog distances and their uncertainties to infer each star's absolute magnitude and associated uncertainty. This allows the method to accommodate BHB stars, which span a wider range of absolute magnitudes than RRL. The volume normalization is evaluated by importance sampling over distance and sky position, accounting for the spatially varying DESI completeness and survey footprint. For models that use DESI data we explicitly correct for the volume excised by the Sgr stream. BHB and RRL stars identified as members of known dwarf galaxies and globular clusters are also excluded from the sample. However since at most five stars per system are removed, we do not excise the corresponding spatial volumes from the normalization integral, as doing so would also exclude unrelated field halo stars. We validated the algorithm for Sgr stream excision using the AuriDESI mocks as discussed in Appendix~\ref{app:sgr_exclusion}.

Assuming vanishing mean streaming motions, $\overline{v_r}=\overline{v_\phi}=\overline{v_\theta}=0$, the velocity second moments in Equation~(\ref{sph_jeans_eq}) are equal to the corresponding dispersions, $\overline{v_i^2}=\sigma_i^2$ \footnote{In figures that follow  showing results for \nimble-A,  ${\overline{v_i^2}}^{1/2} \equiv \sigma_i$}. \nimA{} jointly infers the intrinsic tracer density $\nu(r)$ and radial and tangential velocity dispersion profiles, $\sigr(r)$ and $\sigt(r)$, using a likelihood function that incorporates observational uncertainties and the survey selection function (distance and velocity uncertainties are assumed to be Gaussian distributed but might not be). These profiles are represented as smooth B-splines in $\log r$, with the logarithmic amplitudes at the spline knots as model parameters. Details of the number of knots used, spatial and kinematic likelihoods and volume normalization are given in Appendix~\ref{app:method_nimbleA}.
Finally, to reduce unphysical oscillations  in the enclosed mass profiles \nimA{} imposes a mass monotonicity constraint by penalizing the likelihood for parameters that result in unphysical enclosed mass profiles that decrease with increasing radius.

\nimble-A implicitly assumes that every star can be well modelled
by a halo distribution with Gaussian observational errors.
In reality, there are different stellar populations and catastrophic observational errors,
such as contaminant stars masquerading as RRL and BHB that give incorrect distance estimates.
To prevent obvious outliers from biasing the method,
we  remove a few stars at $r>50$~kpc with $v_{\rm Tan}>600$\kms.
This cut is conservative compared with the expected escape velocity at 50~kpc ($\lesssim450$\kms) even for relatively massive MW models \citep{mcmillan_17}.
Because some of these stars have relatively small formal velocity uncertainties, they are not strongly down-weighted by the likelihood and can disproportionately affect the inferred tangential velocity dispersion. Additional details of the \nimble-A\ formalism, including the use of importance sampling to account for the spatially varying completeness $p_{\rm obs}$, and the more complex DESI DR2 survey footprint are described in Appendix~\ref{app:method_nimbleA}.

\subsection{\nimble-B}
\label{sec:method_nimble-B}

\nimB{}  fits a mixture model to the velocity distribution
using two Gaussian normal components and a fixed outlier distribution, with  Bayesian forward modeling to account for observational uncertainties.
The components of the velocity distributions are assumed to be described by Gaussian normals defined by B-splines for $\sigma_{v_r}(r)$,  $\sigma_{v_{\theta}}(r)$ and $\sigma_{v_{\phi}}(r)$ and mean streaming velocities $\overline{v_r}(r)$, $\overline{v_\phi}(r)$, $\overline{v_\theta}(r)$.
The model includes an  additional secondary Gaussian mixture component to  robustly account for velocity outliers (see Appendix~\ref{app:outlier} for details).
The second velocity moments $\overline{v_r^2}$ and $\overline{v^2_{\mathrm Tan}}$ are computed from the
the total halo velocity distribution using the ($\sigma_i$ and $\overline{v}_i$)
without the outlier distribution and
inserted in the Jeans equation.
To allow for greater freedom and reduce influence from the stiffness of the splines, \nimB{} uses a greater number of spline knots, spaced evenly in galactocentric radius every 500 stars,
typically giving around 10 knots.

Instead of fitting  the tracer density profile from the sample,
\nimB{} adopts an externally determined density profile.
Whilst our 6D samples of RRL and BHB are large, only stellar distances are needed to derive the tracer density profile. As such, larger samples of distances have previously been used to derive tracer density profiles for both BHBs and RRL in the literature. For MW BHBs, \nimble-B\ uses the spherically averaged broken-power-law profile from \citet{Amarante:2024} which is based on over 95,000 BHB stars within 14,000 deg$^2$ selected from the  DESI Legacy Imaging Surveys DR9 \citep{Dey:2019}. For RRL we adopt the broken-power-law profile from two pencil-beam surveys  \citep[HOWVAST and HITS,][]{Medina:2024}. Since they are pencil beam surveys they contain  only $\sim 400$ stars within $\sim 350$ deg$^2$ but they extend out to 120~kpc.  Both of these profiles give broken power laws with an inner and outer slope and a break radius. To mitigate the effect of  the discontinuous logarithmic gradients of the broken power law profiles we approximate the fits by an $\alpha-\beta$ profile for which the density and its continuous gradient are given by:
\begin{eqnarray}
\nu(r) & \propto & \frac{1}{(r/a)^\alpha(1+r/a)^{\beta-\alpha}}, \label{eq:alpha-beta}\\
\frac{d\ln\nu}{d\ln{r}} & = &-\alpha -(\beta-\alpha)\frac{r}{a+r},
\label{eq:alpha-beta_slope}
\end{eqnarray}
where $\alpha$ and $\beta$ are the inner and outer power-law slopes respectively, and
$a$ determines the turn-over radius.
For use on AuriDESI, we assume the number density profile can be approximated by fitting a spline to spherical number density profiles of parent star particles of the mock RRL and BHBs in the AuriDESI catalogues.  

In addition, \nimB{} imposes physically motivated priors to help fitting.
This includes a monotonicity constraint on the enclosed mass profile to avoid unphysical decreases in enclosed mass with increasing radius,
and a mild monotonicity constraint on the second velocity moments requiring them to decline with radius.  
See Appendix~\ref{sec:fitting} for details.

\subsection{Estimating M200}
\label{sec:M200}

The non-parametric \nimble\ mass profiles are constrained only over the radial range sampled by the data and cannot be extrapolated directly to the virial radius. 
To estimate the total mass $\mtwo$,
we fit a parametric dark matter halo profile to each of the four inferred enclosed mass profiles.
We adopt a NFW halo \citep{NFW:97} together with the fixed baryonic mass distribution from the  {\texttt{MilkyWayPotential2022}}   \citep{Gala2022}.

The NFW mass and concentration are constrained by fitting the enclosed mass profiles between 30 and 80 kpc, using the mass enclosed values evaluated at the spline knots. This avoids the inner region where baryons contribute more strongly and the spherical Jeans approximation is less reliable.
These fits are performed without an informative concentration prior, as we find the true Auriga haloes have concentrations higher than  the literature mass concentration relations determined from cosmological simulations, likely due to the effects of baryonic contraction 
\citep{Callingham:2020,Cautun:2020}.
The resulting posterior distributions are used to infer $M_{200c}$ for each method and tracer, marginalizing over the halo concentration.

\section{Validation on AuriDESI Mock Catalogs }
\label{sec:validation}

We test the performance of \nimA{} and \nimB{} on the AuriDESI RRL and BHB catalogues;
the recovered velocity dispersion, velocity anisotropy and tracer density
by comparing them with the corresponding true distributions.
The true profiles are determined from representative star particles,
 selected from the Auriga simulations to match the age and metallicity range of the generated RRL and BHB AuriDESI stars.
We analyze the model fits of both implementations, their accuracy, and the limiting assumptions of the spherical Jeans equations.

\begin{figure}[t]
\begin{center}
\includegraphics[width=\columnwidth]{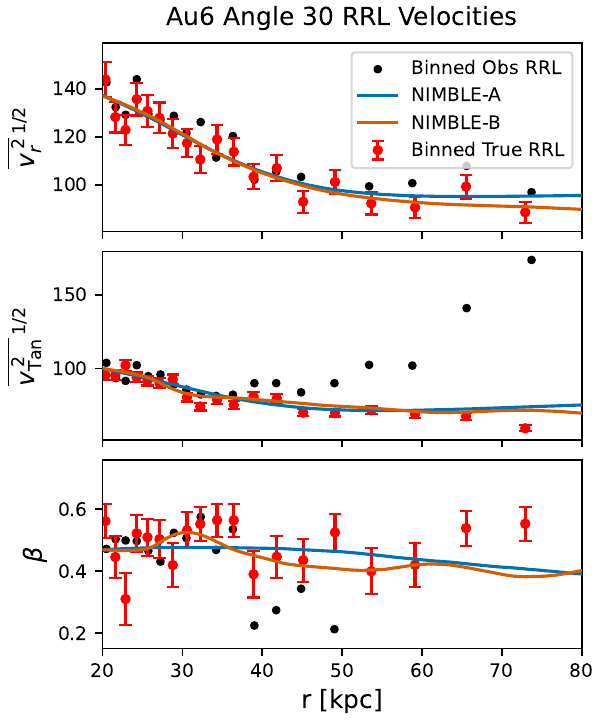}
\end{center}
\caption{
Radial and tangential velocity dispersion and anisotropy profiles ($\sigma_r$, $\sigma_{\rm Tan}$, $\beta$) for RRL in Au-6 (angle=$30^\circ$) reconstructed using NIMBLE-A (blue curves) and NIMBLE-B (orange curves). The red points show velocity dispersions obtained by binning the true velocities of the mock stars; both versions of NIMBLE successfully recover the true underlying kinematics. Error bars on the binned true dispersions (red points) represent sampling uncertainties, estimated as $\sigma/\sqrt{2(N-1)}$, where $N$ is the number of stars per bin. The black points show the corresponding naive dispersion estimates obtained directly from the error-convolved observed velocities, without accounting for individual observational uncertainties. Error bars are omitted for these points because the sampling uncertainties alone do not account for measurement errors. The strong rise in the naive tangential dispersion at large radii illustrates the effect of observational uncertainties when they are not explicitly modeled.
}
\label{fig:Au6_30_RRL_VelFits}
\end{figure}

\subsection{Comparison of NIMBLE-A and NIMBLE-B results for a single mock}
\label{sec:Au06_30}

First, we consider the fits to a single mock; Auriga halo 6 at the 30$^\circ$ viewing angle (hereafter Au-6-30).

The recovered second moments of the radial and tangential velocity distributions, and velocity anisotropy $\beta$,
can be seen in Figure~\ref{fig:Au6_30_RRL_VelFits}.
Gaia proper motion uncertainties increase toward faint magnitudes and distance uncertainties also increase with increasing galactocentric radii. The conversion $v_{\rm Tan}=4.74,\mu_{\rm Tan}d$ therefore amplifies both proper motion and distance uncertainties.  Consequently, the naive error-convolved second moments of the tangential velocity rises sharply with radius
despite the true intrinsic dispersion  declining. 
Both implementations account for the observational uncertainties and
recover the intrinsic dispersion and anisotropy profiles well.
The smaller-scale velocity variations are better traced by \nimB{}, as it typically has twice as many spline knots as \nimA{}
(typically 10 and 5 respectively).

\begin{figure}[t]
\includegraphics[trim=0pt 0pt 0pt 5pt, clip, width=\columnwidth]{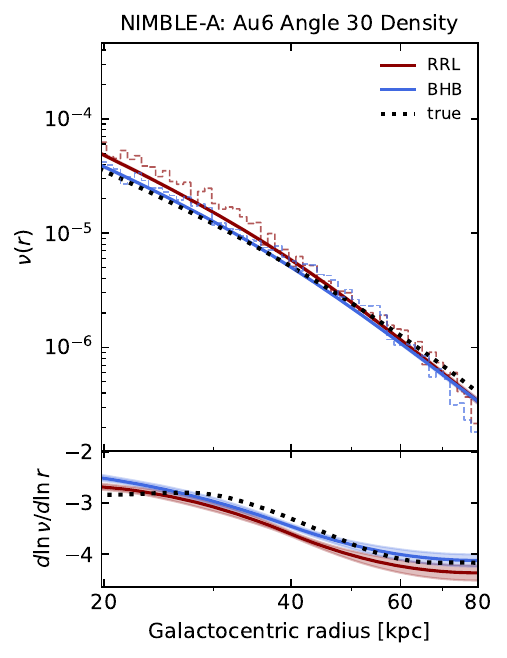}
\caption{{\it Top:} Tracer density profile (in arbitrary units) recovered by \nimble-A with $1\sigma$ error bands for
BHB stars (blue) and RRL stars (red) in Au-6 at  viewing angle=$30^\circ$. The histogram is the density profile when the selection function is not properly accounted for.
\textit{Bottom:} Logarithmic gradient of the tracer density that enters the Jeans equation.
}
% Fig made with: /python_code/Auri_Fig2_Tracer_density_RRL_BHB.ipynb
\label{fig:dens_H06_30}
\end{figure}

For the same mocks, Fig.~\ref{fig:dens_H06_30}  shows the tracer density profile recovered by \nimA{}, compared to the true profile.
The histogram shows the naive uncorrected estimate of the tracer density obtained directly from the observed radial counts by dividing by the corresponding spherical shell volumes,
without accounting for the survey selection function.
Its overall amplitude is rescaled to that of the recovered density profile for comparison; this rescaling does not alter its radial shape.

The relevant quantity for the Jeans Equations (Eq.~\ref{sph_jeans_eq}) is the logarithmic gradient $d\ln{\nu}/d\ln{r}$ (lower panel).
While the overall form of the gradient (including the turn over radius) is recovered, the fit profile deviates from the true spherically averaged density profile by more than $1\sigma$ both at small and intermediate galactocentric radii.
For RRL, $d\ln{\nu}/d\ln{r}$ is steeper than the true profile for $r\gtrsim 25$kpc. 
For BHB, however it is steeper than the true profile for 
$20\lesssim r/{\rm kpc}\lesssim 70$
but agrees with the true profile thereafter.
We found a similar pattern (tracer profiles better recovered for BHB than RRL) for other halos and other views and our test indicate that the differences can be largely attributed to the differences in the way the selection functions are computed for the two samples.
\begin{figure}[t]
\begin{center}
\includegraphics[width=0.8\columnwidth]{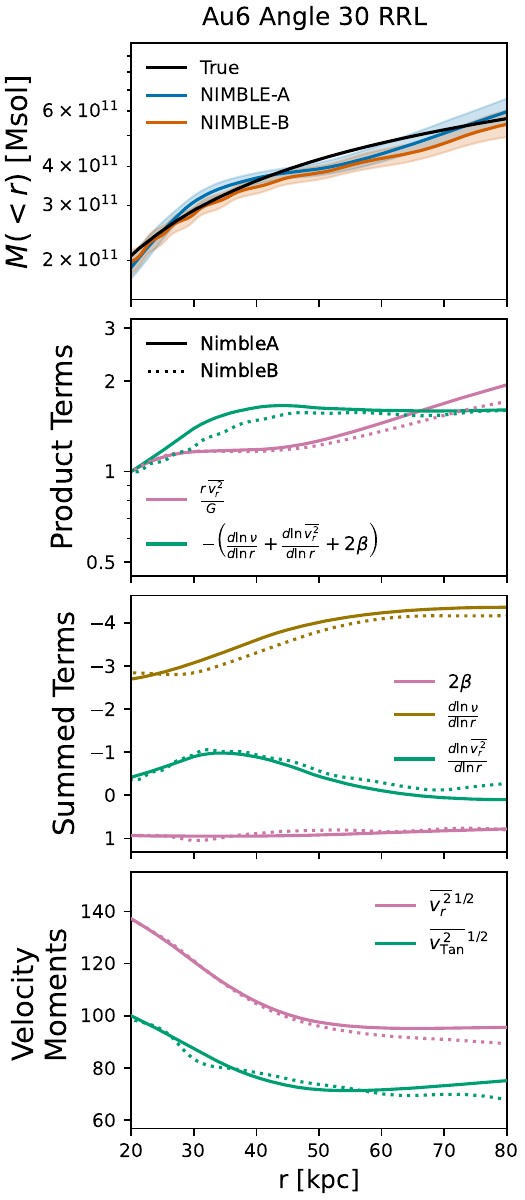}
\end{center}
\vspace{-0.3cm}
\caption{
The input, intermediate, and final values of the Jeans equations for both versions of \nimble{}
applied to the mock RRL catalog for Au-6, angle=$30^\circ$.
{\it Top:} Enclosed mass profiles with \nimble-A (blue) and \nimble-B (orange) compared with the
truth (black).
The solid curves show the median of the posterior probability distributions while the error bands show the 16th-84th percentile credible intervals.
{\it Second:} The sum of the quantities in the 3rd row as well as the leading factor in eq.~\ref{sph_jeans_eq},
normalized at 20~kpc to unity for comparison.
(\nimble-A in solid  and \nimble-B dotted).
{\it Third:} The individual summed terms within parenthesis in eq.~\ref{sph_jeans_eq}.
{\it Bottom:} Radial and tangential velocity moment profiles.
}
\label{fig:Au6_30_Nimble_A_B_JeansTower}
\end{figure}

The step-by-step process of using these quantities in the  Jeans Equation to calculate enclosed mass
can be seen in Figure~\ref{fig:Au6_30_Nimble_A_B_JeansTower},
where each panel shows intermediate quantities.
Starting with the velocity moments at the bottom (similar to Fig.~\ref{fig:Au6_30_RRL_VelFits}),
we see broad agreement between the methods until larger radii where the result with \nimble-B flattens off while \nimble-A produces a slight rise. Moving upwards (3rd panel), we have the terms that contribute to the summed component in the Jeans equation 
($\frac{d \ln \nu}{d \ln r} + \frac{d \ln \overline{v_r^2}}{d \ln r} +  2\beta  $).
The biggest difference is in number density slope term
which is unsurprising since it is the primary way in which the two implementations differ.
There is a small offset in the radial velocity slope 
(note the derivative is more sensitive than the linear term)
and negligible  difference in the $\beta$ profiles.

In the next panel up (second panel) we have the two terms whose product is proportional to the mass enclosed. It immediately stands out that the radial velocity terms are very similar,
whereas the sum terms show a clear difference.
Finally, in the top panel we see the  enclosed mass profile,
where both implementations recover a fairly good estimate for the true profile. Although both underestimate the enclosed mass at intermediate radii. 
The additional wiggles of \nimB{}, and the larger fluctations of \nimA{},
can be traced back to the individual terms.
The largest differences can consistently be attributed to the
two derivative terms; the slope of the number density profile,
and the radial velocity dispersion profile.

\begin{figure*}[p]
\begin{center}
\includegraphics[trim=0pt 0pt 0pt 0pt, clip, width=0.75\textwidth]{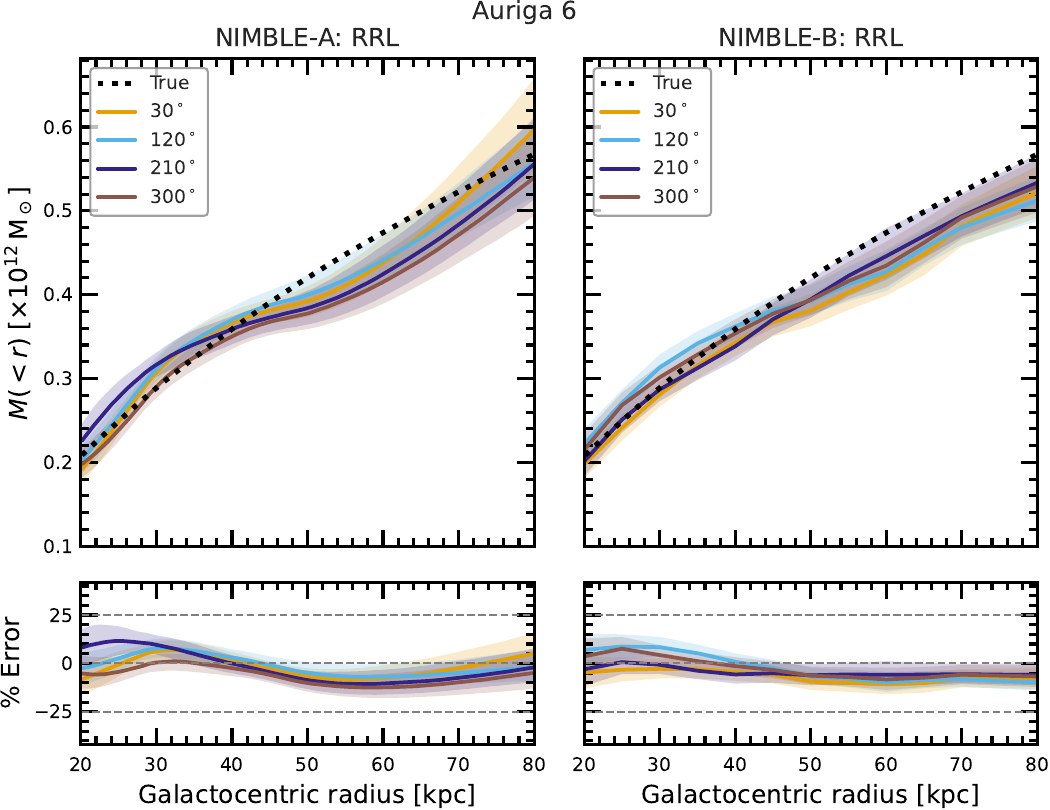}
\includegraphics[trim=0pt 0pt 0pt 0pt, clip, width=0.75\textwidth]{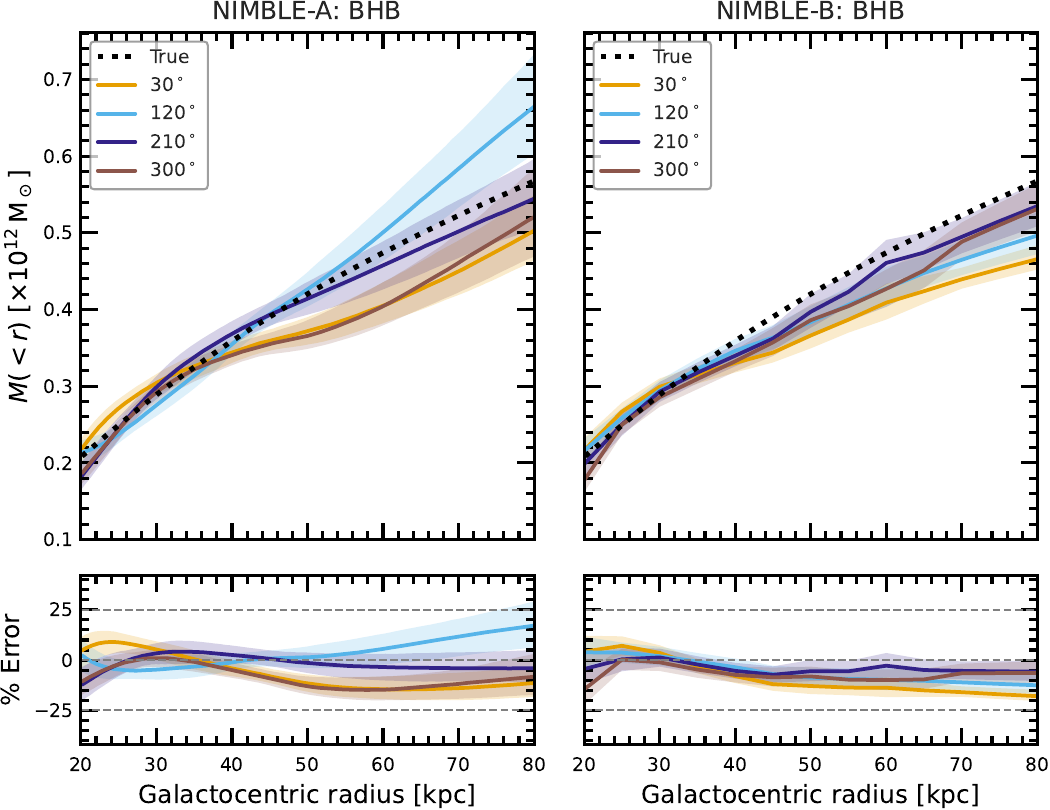}
\end{center}
\caption{Enclosed mass profiles recovered by \nimble-A (left panel) and \nimble-B (right panel) in Au-6 for RRL (top row) and BHB (bottom row). Solid curves show the median of the posterior probability distributions along with the 16th-84th percentile (1$\sigma$) credible intervals for different viewing angles. Dotted black curves show the true mass profile (including all dark matter and baryonic particles). The lower subpanels in each plot show the percentage error relative to the true enclosed mass profiles. 
}
% fig made with Multi_model_plotsAuriDESI_NIMBLEA_NIMBLEB.ipynb
\label{fig:Au6_Menc}
\end{figure*}

\subsection{Testing Against the Mock Catalogue}
\label{sec:auri_halos_all}

For a single halo,
across the four different viewing angles  we see variation in the velocity distributions,
number density profiles, and inferred mass enclosed profiles (see Fig.~\ref{fig:Au6_Menc}).
While the accuracy of the recovered mass profiles differs between methods,
the differences associated with viewing angle and tracer population (BHB vs. RRL) are comparably large even for a single method.

There is significantly larger variation with viewing angle seen for \nimble-A's results than for \nimble-B's results. As shown in Figure~\ref{fig:Au6_30_Nimble_A_B_JeansTower}  the enclosed mass profiles result from the sum of three independent terms (two of which are gradients) and a product (eq.~\ref{sph_jeans_eq}) implying that the precise reasons for  differences between the methods/ views are not easy to determine.
At least part of the lower variance for \nimble-B arises from the fact that it assumes the same true  tracer density profile for all viewing angles while \nimble-A recovers this from the tracer sample at each position and is therefore most sensitive to local variations in the samples.

\begin{figure*}[p]
\begin{center}
\includegraphics[trim=0pt 0pt 0pt 0pt, clip, width=0.4\textwidth]{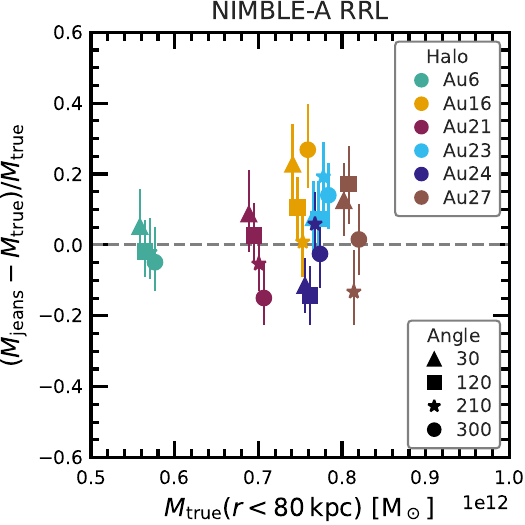}
\includegraphics[trim=0pt 0pt 0pt 0pt, clip, width=0.4\textwidth]{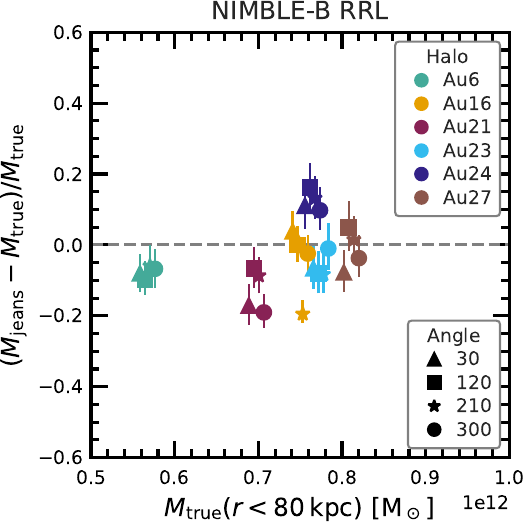}
\includegraphics[trim=0pt 0pt 0pt 0pt, clip, width=0.4\textwidth]{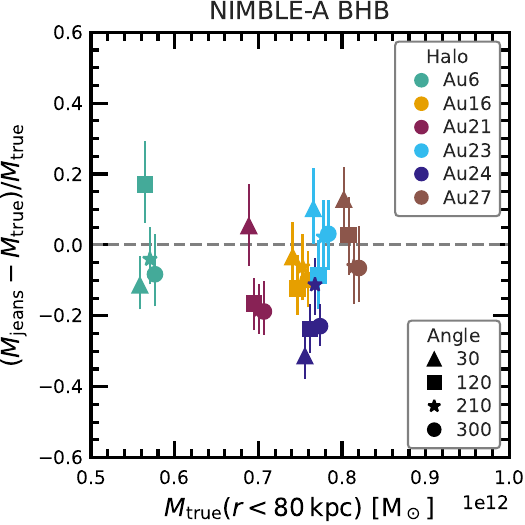}
\includegraphics[trim=0pt 0pt 0pt 0pt, clip, width=0.4\textwidth]{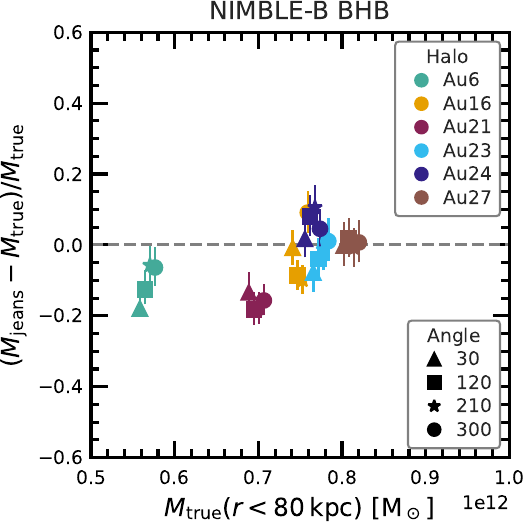}
\end{center}
\caption{Fractional error in enclosed mass vs. true enclosed mass (within 80~kpc) for all  six Auriga halos (colors as indicated in legend) observed at four different viewing angles. The symbols for a particular halo are slightly offset from each other in $M_{\rm true}$ for clarity.  Results are shown for both RRL and BHB stars with both \nimA{} and\nimB{}. Error bars  are the 68\% credible intervals from the posterior probability distributions.
}
\label{fig:mass_enc_all_auri_A_B}
\end{figure*}

\begin{table*}[htbp]
\centering
\caption{Recovery statistics for enclosed mass at 80~kpc for NIMBLE-A and
NIMBLE-B applied to AuriDESI mock samples.}
\label{tab:Auridesi_stats}
\begin{tabular}{lcccccc}
\hline
& \multicolumn{2}{c}{BHB}
& \multicolumn{2}{c}{RRL}\\
\cline{2-3} \cline{4-5} \cline{6-7}
Statistic
& NIMBLE-A & NIMBLE-B
& NIMBLE-A & NIMBLE-B\\
\hline
Mean fractional error
    & -0.069 & -0.043 & +0.039 & -0.033 \\
Overall scatter
    & +0.120 & +0.087 & +0.116 & +0.095\\
Inter-halo scatter
    & +0.092 & +0.080 & +0.083 & +0.087\\
SEM among halos
    & +0.038 &  +0.033 & +0.034 & +0.035\\
Mean intra-halo scatter
    & +0.089 & +0.043  & +0.091 & +0.050 \\
\hline
\end{tabular}
\end{table*}

By considering the wider sample of 6 Auriga haloes, we can assess how the dynamical state of the halo may affect the estimate.
Figure~\ref{fig:mass_enc_all_auri_A_B} shows the fractional error in enclosed mass at 80~kpc versus the true enclosed mass at that radius for all 6 Auriga halos from all four viewing angles. The colors indicate the different halos while the viewing angles are indicated by different symbols. For each halo the true mass ($x$-axis) for the different angles are slightly displaced to improve visibility. Results are presented for both versions of \nimble\ and for both tracers.
Au-6 and Au-21 have had the most quiescent merger histories and both implementations recover the masses of these halos to better than 15\%  on average for both types of tracers.   

Despite the fact that stars associated with intact satellites and streams from progenitors with infall mass $>10^8$\msun\ have been removed from the mock catalogs, several halos (e.g., 16, 23, 24, 27) have ongoing mergers \citep{Monachesi:2019, Riley:2025}. The scatter in the mass estimate within a single halo reflects deviations from both spherical symmetry and dynamical equilibrium, while the halo-to-halo variations reflect the diversity of accretion histories and degree of substructure. 
\nimble-A which estimates the tracer density at each viewing angle instead of assuming the true tracer density profile therefore shows larger variance and larger error bars in the enclosed mass estimates.  The amount of substructure or disequilibrium in the stellar halo, and specifically how much it impacts halo mass estimates, is difficult to assess based on a list of accreted satellite masses, pericenters, and merger times.

\subsection{Comparison of \nimA{} and \nimB{} performance at 80~kpc }
\label{sec:ensemble_avg}

We quantify the accuracy of the two \nimble\ implementations using the fractional error in the enclosed mass,
\begin{equation}
    \Delta_M =
    \frac{M_{\rm Jeans}(<80\,{\rm kpc}) -
          M_{\rm true}(<80\,{\rm kpc})}
         {M_{\rm true}(<80\,{\rm kpc})}.
\end{equation}
For each of the six AuriDESI halos, we first average $\Delta_M$ over the four viewing angles, since different views of the same halo should not be regarded as independent realizations. Table~\ref{tab:Auridesi_stats} shows:\\ 
- Mean fractional error for each method and tracer. \\
- Overall scatter across all 24 measurements for a single method and tracer measuring total variation.\\
- Inter-halo scatter: the standard deviation of the six halo means measuring halo-to-halo variation.\\
- SEM among halos: standard-error of means, the inter-halo scatter divided by $\sqrt{6}$ measuring  the statistical uncertainty in the estimated mean bias.\\
- Mean intra-halo scatter: mean of the six standard deviations across viewing angles measuring sensitivity to viewing angle.

Both methods underestimate the enclosed mass at 80~kpc for BHB when averaged over all halos/views (6.9\% for \nimble-A and 4.3\% for \nimble-B). For RRL however \nimble-A overestimates the mass by 3.8\% while \nimble-B underestimates it by 3.3\%. 

The  overall scatter over all halos/views for \nimble-A is slightly larger
($\sim 12$\%) than  for \nimble-B (8.7-9.5\%) for both RRL and BHB. 
The inter-halo scatter for both methods is quite comparable (8-9\%).
The intra-halo scatter among the four viewing angles is systematically larger for NIMBLE-A than for NIMBLE-B, averaging 8.9\% (9.1\%) for BHB (RRL), compared to 4.3\% (5.0\%) for NIMBLE-B. This difference is expected given the different treatments of the tracer-density profile.%: \nimble-B uses the same true density profile for all views while \nimble-A recovers it from the sample.

\begin{figure}
\begin{center}
\includegraphics[width=\columnwidth]{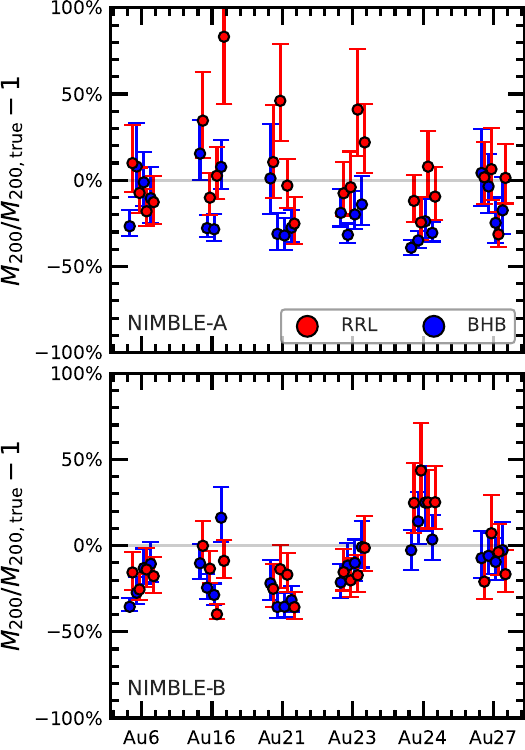}
\end{center}
\caption{Relative percentage error on $\mtwo$ for all AuriDESI mocks obtained by \nimble-A and \nimble-B. These estimates are grouped by AuriDESI Halo, with red  and blue points representing RRL and BHB based estimates respectively.
}
\label{fig:m200_bias}
\end{figure}

Similar to our results at $80$~kpc, Figure~\ref{fig:m200_bias} shows the relative percentage error in the recovered  $\log(\mtwo)$. The biases seen at 80~kpc largely persist out to $r_{200c}$: \nimble-A RRL slightly overestimate $\mtwo$ on average, while \nimble-B BHB underestimate it; \nimble-B underestimates $\mtwo$ in most individual halos for both tracers. The scatter in $\mtwo$ for \nimble-A is larger than for \nimble-B.

The results in this subsection show that even a single algorithm when applied to two different tracers can result in different biases and scatter, within a halo at different viewing positions or with different tracers.
Additionally, small justifiable differences in the implementation, even for two methods which are as closely related as \nimble-A and B,  can produce such differences. 

\subsection{Creating a Joint Mass Estimate \label{sec:joint}}

Although both implementations recover the true enclosed masses of the AuriDESI halos at 80~kpc with relatively small ensemble-averaged biases (Section~\ref{sec:ensemble_avg},
Table~\ref{tab:Auridesi_stats}, Fig.~\ref{fig:m200_bias}),
the four estimates are not statistically independent,
since they are derived from overlapping observational samples and share the underlying assumptions of spherical Jeans modeling.

We now  use the estimated biases from the mock catalogs to  combine the four estimates using statistically robust procedure that accounts for their individual biases, uncertainties, and correlations.

The methodology was developed for the DESI Milky Way Mass Key Project \citep{DESI:2026mwmass} for the four methods used there and is adapted here for the two version of \nimble\ used in this work.
The methodology is described briefly below but readers are referred to the Key Project paper for a detailed description. 

We first obtain a joint estimate of the enclosed mass profile, $M(<r)$,
over the range $20\leq r/{\rm kpc}\leq80$  by combining the posterior distributions from the four method-tracer combinations.
The combination is performed in logarithmic mass,
using the 24 AuriDESI mock realizations to calibrate the systematic bias and scatter of each estimate as a function of radius.

The residuals relative to the true enclosed masses can also be used to estimate the covariance between the four estimates,
accounting for correlations arising from shared data and sensitivity to halo substructure and departures from dynamical equilibrium.
Because the covariance is estimated from a limited number of mocks,
the off-diagonal terms are regularized using covariance shrinkage,
and additional systematic uncertainty floors are included to prevent any single estimate from dominating the combined result.

At each radius, the four bias-corrected mass estimates are combined by maximizing a multivariate Gaussian likelihood that includes both their statistical uncertainties and the mock-calibrated systematic covariance.
Asymmetric posterior uncertainties are approximated using split-Gaussian distributions.

Similarly, we combine the four $M_{200c}$ estimates using the hierarchical Bayesian calibration described in \citet{DESI:2026mwmass}.
In a allows for systematic uncertainty floors and rescaling of the reported statistical uncertainties.
The four bias-corrected estimates are combined using covariance-weighted averages, with regularization to limit the influence of any single method tracer combination.
Uncertainties in the calibration parameters are propagated into the final posterior distribution.

\begin{figure}
\begin{center}
\includegraphics[width=\columnwidth]{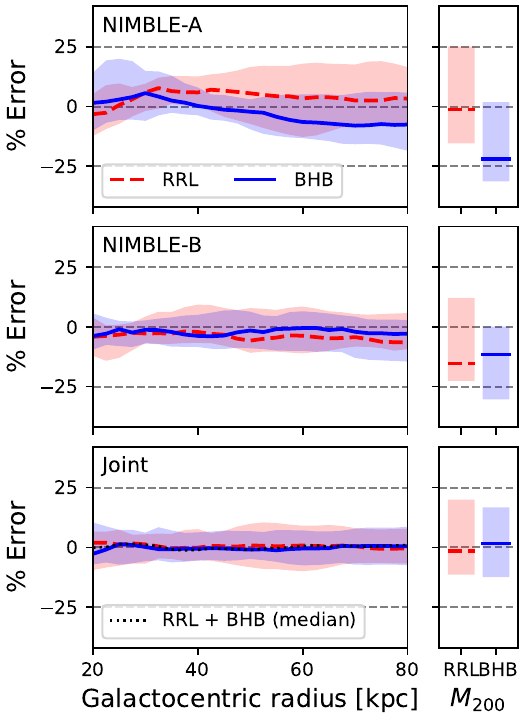}
\end{center}
\caption{Median bias and scatter for the estimated mass enclosed \nimA{} and \nimB{}
on both RRL and BHB tracers across all AuriDESI mock catalogues.
The left panels show the bias for the enclosed mass $M(<r)$ and the right panels show the bias for $\mtwo$.
The joint estimate at the bottom is calculated from combining both methods (see text for details).
}
\label{fig:menc_bias}
\end{figure}

The average error in the enclosed mass estimates as a function of radius across the mock sample, can be seen in Figure~\ref{fig:menc_bias}~(left) and the average $\mtwo$ estimates in Figure~\ref{fig:menc_bias}~(right).
For \nimA{}, the slight RRL overestimate is relatively constant with no bias in the $\mtwo$ estimate. In contrast
 the BHB estimates show an underestimate which is increasing with increasing radius.
This continues all the way to the virial radius such that $\mtwo{}$ is on average  $\sim20\%$ underestimated.
For \nimB{}, there are no strong bias trends in the enclosed mass over $20\leq r/{\rm kpc}\leq80$ but $\mtwo{}$ for both the RRL and BHB is underestimated by $\sim15\%$. The bias corrected joint-estimate from both methods and both tracers (bottom panels) shows almost no bias over $20\leq r/{\rm kpc}\leq80$ and little bias in $\mtwo$ demonstrating the value of the joint estimate.

\section{Milky Way Mass Profile from DESI RRL and BHB stars}
\label{sec:results_desiloa}

We now apply \nimble-A and -B to the MW stellar halo,
using the DESI DR2 RRL and BHB samples described in Section~\ref{sec:rrl_bhb}.

\subsection{Tracer Density Profiles from \nimble-A}
\label{sec:nimA_loatracer}
\begin{figure}[t]
\begin{center}
\includegraphics[trim=0pt 0pt 0pt 0pt, clip, width=0.91\columnwidth]{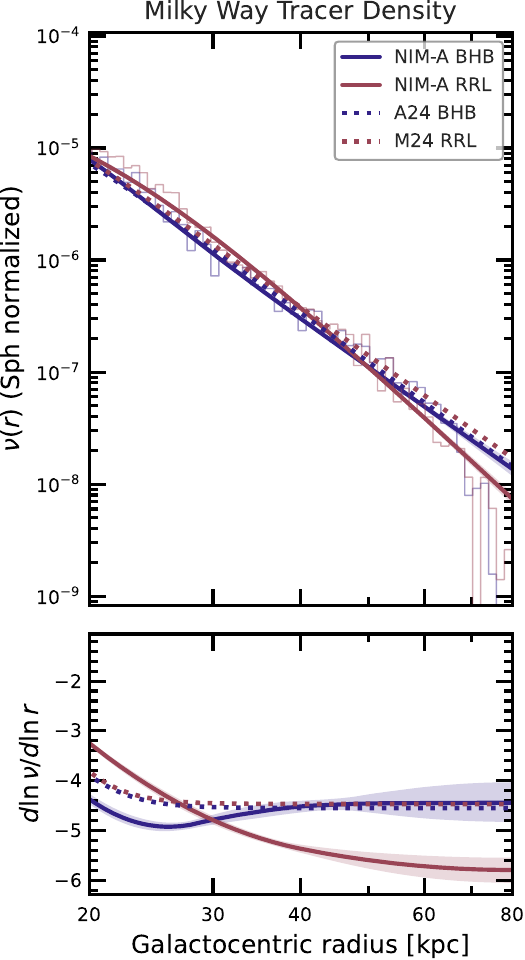}
\end{center}
\caption{Top: Tracer density profiles with 68th percentile credible intervals obtained by \nimble-A for DESI-DR2 BHBs
(dark blue) and RRL (dark red).
The dotted curves are the corresponding external broken power law profiles for MW BHB  \citep{Amarante:2024}
and MW RRL \citep{Medina:2024} respectively that are used by \nimble-B.
Bottom: logarithmic gradients of tracer profiles (1st term in parenthesis in the eq. ~\ref{sph_jeans_eq}).
}
\label{fig:nimA_ext_dens}
\end{figure}
\begin{figure}
\begin{center}
\includegraphics[width=\columnwidth]{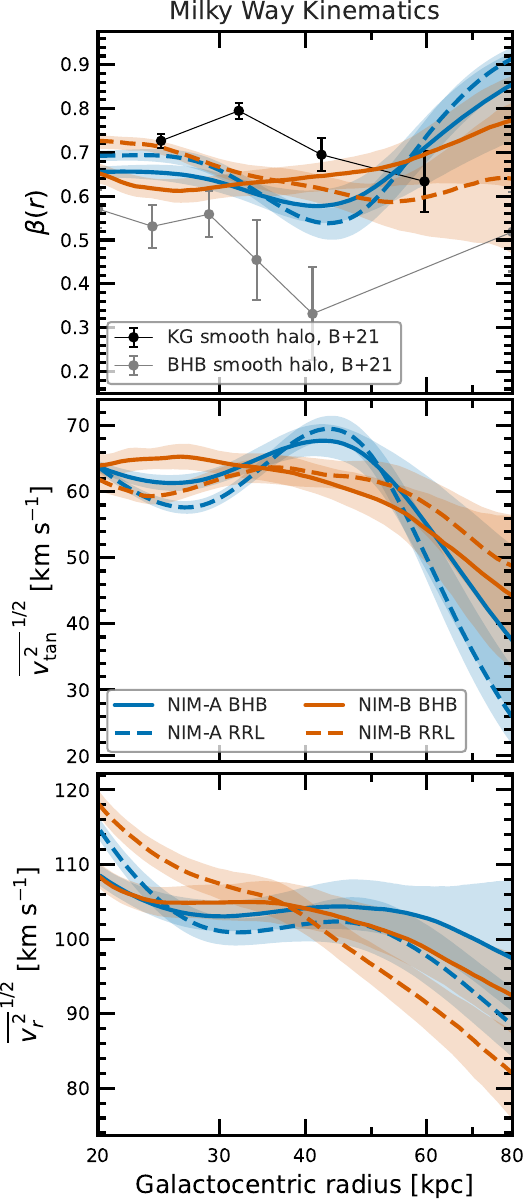}
\end{center}
\caption{Top: The median values of the posterior probability distributions of anisotropy profiles with 1$\sigma$ error bands obtained by \nimble-A and \nimble-B for RRL  and BHB (as indicated by the legends).
The markers in the top panel show the anisotropy values estimated by \citet[][B+21]{Bird:2021} for
\CHECK{``smooth halo'' K-giants with [Fe/H]$<-1$ and ``smooth halo'' BHB stars}.
Middle, and bottom panels show tangential and radial velocity dispersion profiles respectively recovered by \nimble-A and \nimble-B.
}
\label{fig:MW_beta_sig}
\end{figure}

Figure~\ref{fig:nimA_ext_dens}~(top) shows the two external tracer density profiles (broken power-laws)  for BHB \citep[][A24]{Amarante:2024} and RRL \citep[][M24]{Medina:2024}  used by \nimble-B.
The density profiles used by \nimble-B are approximations to broken power-law profiles  obtained using eq.~\ref{eq:alpha-beta} (and the logarithmic gradient $\diff \ln{\nu}/\diff\ln{r}$, eq.~\ref{eq:alpha-beta_slope}).
The top panel also shows the median of the posterior distributions for the tracer density profiles recovered by \nimble-A  with 16th-84th percentile credible intervals while the lower panel shows $\diff \ln{\nu}/\diff\ln{r}$.
To facilitate comparison of their shapes, all tracer density profiles in Figure~\ref{fig:nimA_ext_dens} are rescaled to have the same normalization,
such that $\int_{\rm 10~kpc}^{\rm 80~kpc}{4\pi r^2\nu(r)}= 1$.
This rescaling affects only the overall amplitude of each profile and leaves the logarithmic density slopes $\diff\ln{\nu}/\diff\ln{r}$ (bottom panel) that enters the Jeans equation unchanged.

\cite{Amarante:2024} fit various  broken power-law profiles to  BHB in different parts of the sky with break radii varying from 11-24~kpc and  outer slopes varying from $-3.8^{+0.2}_{-0.3}$ to $-5.7^{+0.3}_{-0.3}$. We use their average profile over the Legacy Survey DR9 \citep{Dey:2019} footprint (14,000 deg$^2$) which has a break-radius of $19.1^{+1.7}_{-1.8}$~kpc and inner and outer power-law slopes of ($-2.9^{+0.2}_{-0.1}, -4.5\pm0.1$)  respectively. In contrast the \citet{Medina:2024} profile is based on two pencil beam surveys ($\sim300$deg$^2$) and has a break radius of 18~kpc and inner and outer power-law slopes of ($-2.05^{+0.13}_{-0.10}, -4.47^{+0.11}_{-0.18}$).
Since the $x$-axis of Fig.~\ref{fig:nimA_ext_dens} starts beyond the break-radii of both external profiles, the logarithmic gradients for both external profiles in the lower panel appear almost flat.

Figure~\ref{fig:nimA_ext_dens}~(bottom) shows that the logarithmic gradient of the \nimble-A BHB tracer density profile is more negative than for the \cite{Amarante:2024} profile 
until $\sim 38$~kpc but matches it beyond that radius.
The density profile for RRL obtained by \nimble-A  has a  shallower inner slope than the \citet{Medina:2024} profile for $r\lesssim 25$~kpc but gets increasingly steeper beyond that radius with an average outer logarithmic slope ($40\leq r/{\rm kpc}\leq80$) of $-5.7\pm0.2$. This is much steeper than all other literature profiles for RRL. 

There is also considerable variation in the literature on the stellar density profiles of RRL stars with estimates ranging from single power-law profiles with slope
$-4.09 \pm0.1$ ($40<r/{\rm kpc}<300$) \citep{Feng:2024}, $-4$ ($0.2<r/{\rm kpc}<120$) \citep{Lucey:2026} to double power-law profiles with outer slope $-5.4\pm0.5$  ($24<r/{\rm kpc}<60$) \citep{Zinn:2014}, $-4.8\pm0.4$  ($22<r/{\rm kpc}<50$) \citep{Ablimit:2018}, $-5.42^{+0.13}_{-0.14}$ ($32<r/{\rm kpc}<100$) \citep{Stringer:2021}, $-3.99^{+0.75}_{-1.33}$  ($31 <r/{\rm kpc}<80$) \citep{Chen:2023} \footnote{For the double power-law profiles the lower value of the radial range is the break radius.}. 

Our tests with the AuriDESI mocks showed that tracer density profile slopes ($d\ln\nu/d\ln{r}$) were not as well recovered as the velocity dispersion profiles. The tracer density profiles especially at large radii are particularly sensitive to  the number of tracers which decline much more rapidly beyond 40~kpc for the Milky Way samples than for the AuriDESI mocks. We will see in Section~\ref{sec:menc_results} that the differences between the BHB and RRL tracer density profiles recovered by \nimA{} and the ones assumed by \nimB{} cause significant differences between their enclosed mass profiles. 

\subsection{Velocity Dispersion and Anisotropy Profiles }
\label{sec:loa_beta}

Figure~\ref{fig:MW_beta_sig}~(top) shows the velocity anisotropy ($\beta$) profiles recovered for both tracers by both \nimble\ implementations.
All the anisotropy profiles for BHBs and RRL are highly radial and agree fairly well with each other (within their respective uncertainties) out to $\sim 50$~kpc. The $\beta(r)$ profiles from \nimble-B rise slightly beyond 50~kpc, while the profiles recovered by \nimble-A rise more sharply beyond this radius.  
There are  four possible causes for the differences in the radial and tangential second velocity moment profiles:
(a) \nimB{} accounts for and removes a velocity outlier/contaminant population while \nimA{} does not; 
(b) both DESI RRL and BHB samples decline far more rapidly beyond 40~kpc than the AuriDESI mock samples, making the estimates at $r>40$~kpc more sensitive to small number statistics and knot placement which differ between the methods; 
(c) \nimB{} imposes a mild monotonicity constraint on the velocity dispersion profiles (see Appendix.~\ref{app:method_nimbleB});
(d) \nimA{} assumes zero mean streaming velocities while \nimB{} does not.
%(e) 
Relevant to point (a) for the MW data it is difficult to be confident that there are no contaminants e.g., blue stragglers mistakenly considered BHBs or disk/thick disk RRL mistakenly considered as halo tracers.

Figure~\ref{fig:MW_beta_sig}~(top) also shows $\beta$ measurements from \citet{Bird:2021}. These authors use a clustering algorithm to remove substructure  and restrict their sample to Galactic $|Z|>2$~kpc so their measurements represent the anisotropy of the smooth, diffuse stellar halo (``smooth halo'').

 \CHECK{The ``smooth halo'' K-giants with line-of-sight velocities and distances from the LAMOST  \citep{LAMOST} have [Fe/H]$< -1$} while the BHB stars are from SDSS/SEGUE \citep{Xue:2008, Xue:2011}.
 Both samples are matched to proper motions from Gaia DR2. Their distance precision is 16\% or better for K-giants and
 5\% for BHB stars.
 \citet{Bird:2021, Bird:2019} also find that metal rich K-giants are more radially anisotropic than metal poor ones.

\CHECK{Our anisotropy estimates from DESI-DR2 RRL and BBH with both implementation lie in between the anisotropy estimates of the \citet{Bird:2021} but is broadly overlapping their estimates.
Both studies find predominantly radial orbital anisotropy over much of the overlapping radial range,
although differences are apparent in the detailed radial dependence and between tracer populations.
In particular, the BHB anisotropy profiles inferred by \citet{Bird:2021} are generally less radially anisotropic than
those obtained with either NIMBLE implementation,
especially beyond $\sim 30$ kpc, while the K-giant anisotropy profiles are slightly more radially anisotropic. }

Several factors may contribute to these differences. First, \citet{Bird:2021} identified and removed substructure using clustering in orbital-property space, whereas we exclude stars associated with known dwarf galaxies, globular clusters, and the Sagittarius stream but not from other known tidal debris (such as the Gaia-Sausage-Enceladus  (GSE) accretion event \citep{Belokurov:2018, Helmi:2018} or other streams and disrupted satellites). Second, \citet{Bird:2021} found a strong dependence of anisotropy on metallicity, and differences in the metallicity distributions of the tracer samples may therefore affect the comparison. Finally, the studies employ different methods for estimating the intrinsic velocity dispersions: \citet{Bird:2021} used extreme deconvolution in radial bins \citep{Bovy:2011}, whereas both NIMBLE implementations infer continuous dispersion profiles using spline-based likelihood models. Differences in tracer selection, substructure removal, and modeling methodology may therefore contribute to the observed discrepancies.

\citet{Lancaster:2019} also estimated $\beta$ profiles for halo BHB stars out to 40~kpc and obtained a nearly constant value of $\beta=0.2$ at all radii. We do not show their result since they used a Gaussian Mixture Modeling algorithm to remove radially anisotropic stars that could be members of GSE. Since our analysis does not separate the radial and tangential components of the stellar halo it is not surprising that we obtain more radially anisotropic profiles. 

\citet{Medina:2025_DR1mass} also estimated the anisotropy for both BHB and RRL from DESI-DR1. Their sample was restricted to galactocentric radii $50\leq r/{\rm kpc} \leq 80$. Their method assumed that the observed distribution function is described by a radially independent value of $\beta$ and they estimated $\beta = 0.247^{+0.041}_{-0.043}$  for BHB and $\beta = 0.304^{+0.049}_{-0.048}$ for RRL. These values are significantly less radially anisotropic than our estimates in the same radial range.

Finally \citet{Liu:2022} also  measured a predominantly radial anisotropy for RRL (a heterogenous sample of over 4700 stars assembled from several surveys), although their inferred outer-halo values of $\beta\sim0.5$ are somewhat lower than ours. Their analysis estimates velocity dispersions in radial bins using bootstrap resampling and corrects for measurement uncertainties by subtracting an average error contribution in quadrature, whereas NIMBLE incorporates individual observational uncertainties directly into the likelihood. Differences in sample selection and inference methodology may contribute to the differences between the inferred profiles.

\subsection{Milky Way Mass Profile  out to 80~kpc}
\label{sec:menc_results}

\begin{figure}[t]
\begin{center}
\includegraphics[trim=0pt 0pt 0pt 0pt, clip, width=\columnwidth]{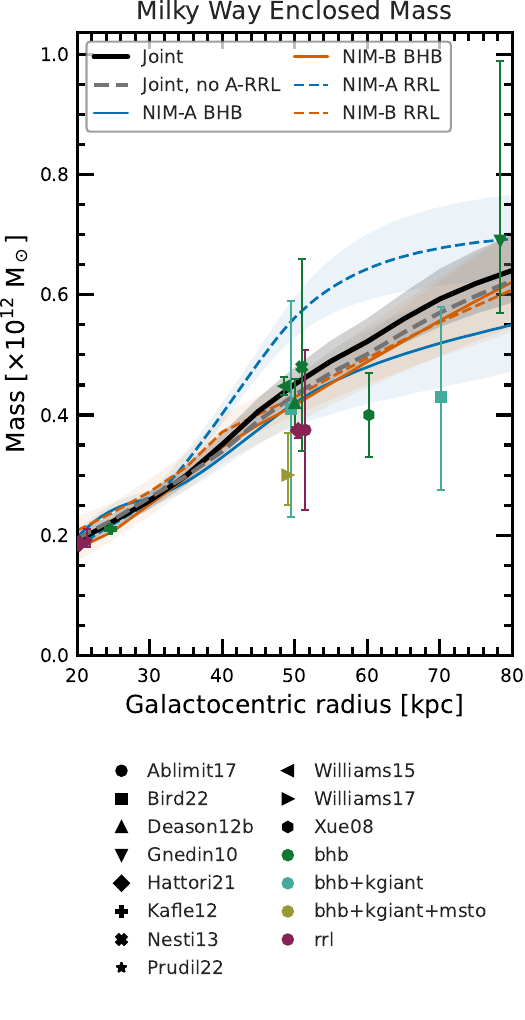}
\end{center}
\vspace{-1cm}
\caption{Medians of the posterior probability distributions along with 68 percentile credible intervals of enclosed mass profiles obtained by applying both versions of \nimble\ for DESI DR2 RRL and BHB (see legends).
The mass profiles shown have not been corrected for the individual biases arising from methods/datasets. The solid black curve with grey hashed error bands shows the joint estimate. Literature  mass estimates that use stars as halo tracers are shown by points.
Here, different measurements at the same radius have been given a small horizontal scatter to reduce overlap.
In grey dashed, the result without the \nimA{} RRL result.
}
\label{fig:menc_mw_RRL_BHB}
\end{figure}

Figure~\ref{fig:menc_mw_RRL_BHB} shows the four individual estimates of the enclosed mass profile for the MW. Our results from BHB stars with both methods and \nimble-B's results for RRL agree with each other within their respective uncertainties over most of the radial range. 
However, \nimble-A's  enclosed mass profile for RRL lies significantly above the other profiles for  $r\gtrsim 35$~kpc, although it flattens out beyond $\sim 60$~kpc. 

To understand why \nimble-A RRL yield a higher enclosed mass for $30\lesssim r \lesssim 80$~kpc we once again examine the inputs to the Jeans equation. Recall that both a more steeply falling tracer density profile (more negative $\diff\ln{\nu}/\diff\ln{r}$) and a less radial (smaller) velocity anisotropy  ($\beta$, eq.~\ref{eq:beta}) can yield a larger enclosed mass at a given radius. The RRL tracer density profile recovered by \nimA{}  
(Fig.~\ref{fig:nimA_ext_dens} is  significantly  steeper than both external profiles \citep{Amarante:2024, Medina:2024} and \nimB's BHB profile beyond $\sim30$~kpc. 
The  $\beta$ profile recovered by \nimA{} and -B for both tracers agree within their uncertainties out to 50~kpc. 
The more negative $\diff\ln\nu/\diff\ln{r}$s for $r\gtrsim 30$~kpc causes the \nimA-RRL enclosed mass profile to rise sharply above the other mass profiles. Beyond 60~kpc \nimA{}'s  anisotropy  profile for RRL is more radial than \nimB{}'s - which pushes the enclosed mass downwards allowing it to flatten out.  We can therefore conclude that the large enclosed mass at $30\lesssim r \lesssim 80$~kpc for \nimA{} RRL is primarily a consequence of the much steeper tracer density profile in that region.  

For the BHBs the  $\diff\ln\nu/\diff\ln{r}$ profile  recovered by \nimA{} matches the \citet{Amarante:2024} profile beyond 40~kpc and the $\beta$ profiles from both methods agree within their uncertainties. 
Together these two factors result in both methods giving  enclosed mass profiles for BHB that agree quite well over most radii.

Figure~\ref{fig:menc_mw_RRL_BHB} also shows two joint enclosed mass profiles.
The black curve and grey shaded region show the joint estimate and its 68\% credible interval obtained by combining all four estimates while the  grey dashed curve shows the joint estimate calculated without \nimA{} RRL.
While we do not have a strong justification for excluding \nimA{} RRL,
it is likely that the steeply declining density profile is the result of our assumed selection function not adequately representing the true one.
Although our tests with the AuriDESI mocks show only a slight bias for RRL,
both the mocks and the \nimble-A method  used the same selection function so do not enable us to determine if the assumed selection function itself is incorrect.
However it is notable that the removal of the \nimA{} RRL from the joint estimate does not change the result very much.
This is because the joint estimate with \nimA{} RRL accounts for a similar overestimate seen for \nimA's results for AuriDESI-RRL seen in Fig~\ref{fig:menc_bias}.

Both combined profiles lie between the individual  \nimble\ estimates but have smaller uncertainties than most individual estimates.  The improvement reflects the complementary information provided by the two tracers and implementations, although its accuracy depends on how well the AuriDESI mocks represent the systematic effects present in the Milky Way. Our joint mass profiles are in good agreement with results from the literature (shown as points in Fig.~\ref{fig:menc_mw_RRL_BHB}). 

\begin{table*}%[H]
\begin{center}
\caption{Summary of Milky Way enclosed mass and  $\mtwo$ results.
The individual rows show the results from the two implementations of \nimble\ for DESI-DR2 RRL and BHB. Joint estimates (calibrated using the AuriDESI mocks) from all four results and without \nimA{}RRL are obtained as discussed in Sec.~\ref{sec:joint}.}
\label{tab:menc_results}
\hspace{-2cm}
\begin{tabular}{l|cccc}
\toprule
Method & $\menc(\leq30)$ & $\menc(\leq50)$ & $\menc(\leq80)$ & $M_{200c}$ \\
     & ($10^{11}$\msun) & ($10^{11}$\msun)  & ($10^{11}$\msun)  & ($10^{12}$\msun)  \\
\midrule
\nimA{} BHB & $2.62^{+0.14}_{-0.13}$ & $4.20^{+0.38}_{-0.40}$ & $5.50^{+0.87}_{-0.78}$ & $0.81^{+0.16}_{-0.12}$ \\
\nimA{} RRL & $2.57^{+0.15}_{-0.13}$ & $5.62^{+0.34}_{-0.33}$ & $6.93^{+0.74}_{-0.69}$ & $1.79^{+0.35}_{-0.27}$ \\
\nimB{} BHB & $2.51^{+0.21}_{-0.19}$ & $4.16^{+0.32}_{-0.31}$ & $6.21^{+0.85}_{-0.75}$ & $1.26^{+0.52}_{-0.31}$ \\
\nimB{} RRL & $2.72^{+0.21}_{-0.19}$ & $4.30^{+0.33}_{-0.30}$ & $6.09^{+0.98}_{-0.70}$ & $1.09^{+0.48}_{-0.25}$ \\
\midrule
Joint         & $2.57^{+0.15}_{-0.14}$ & $4.51^{+0.29}_{-0.27}$ & $6.41^{+0.59}_{-0.53}$ & $1.49^{+0.35}_{-0.30}$ \\
 Joint (no \nimA{} RRL) & $2.63^{+0.17}_{-0.16}$ & $4.33^{+0.30}_{-0.29}$ & $6.24^{+0.69}_{-0.59}$ & $1.16^{+0.33}_{-0.27}$ \\
\bottomrule
\end{tabular}
\end{center}
\end{table*}

\begin{figure*}
\begin{center}
\includegraphics[trim=0pt 0pt 0pt 0pt, clip, width=0.9\textwidth]{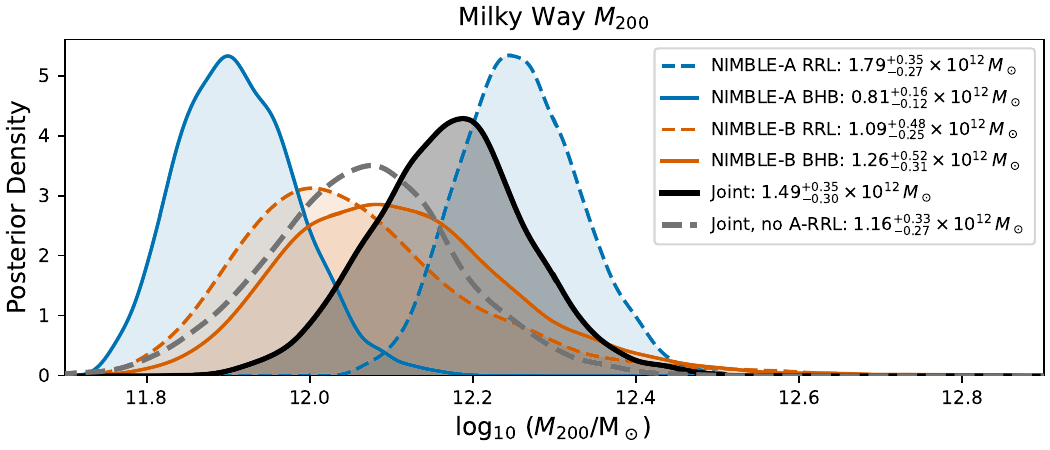}
\end{center}
\caption{
Posterior probability distributions for $\mtwo$\ computed for each method and tracer as discussed in Sec.~\ref{sec:M200}. The posterior probability distribution for the joint estimate of $\mtwo$ is shown in the black distribution. The joint estimate without \nimA{}RRL is the grey dashed curve.}
\label{fig:NFW_fit_M200}
\end{figure*}

\subsection{Virial Mass of the Milky Way }
\label{sec:M200}

Figure~\ref{fig:NFW_fit_M200} shows the individual $\mtwo$ posterior distributions and the joint estimate, while Table~\ref{tab:menc_results} summarizes the results. The four individual estimates span a substantial range, reflecting both differences in the inferred enclosed mass profiles and the additional uncertainties associated with extrapolation to the virial radius. Combining both  \nimble\ implementations and tracers, we obtain 
$M_{200c}  = 1.49^{+0.35}_{-0.30}\times10^{12}\,M\odot.$
Excluding the \nimA{} RRL result gives  $1.16^{+0.33}_{-0.27}\times10^{12}\,M\odot$.
As discussed in Section~\ref{sec:joint} the method to calculate both of these results have been calibrated on the AuriDESI
results to give an unbiased estimate.

These estimates are consistent within their uncertainties with  other recent measurements of the Milky Way's virial mass \citep[c.f.][]{wang_20}.
We emphasize, however, that $\mtwo$ is an extrapolated quantity that depends on the assumed NFW halo profile and baryonic mass model, whereas $M(<80,{\rm kpc})$ is constrained directly by the stellar kinematics.

%\subsection{M200}

%Discussion of M200 Fitting.

%Key plot is C200 vs M200, discuss? Add histograms and central estimates for c200 M200 values.

\section{Discussion and Conclusions }
\label{sec:conclude}

% \TC{Data limited beyond 50 kpc.}
% \TC{Sigma vi }

In this supporting paper to the DESI Milky Way Mass Key Project \citep{DESI:2026mwmass}, we have used two implementations of the non-parametric spherical Jeans method \nimble\ \citep{Rehemtulla:2022} to measure the mass profile of the MW from DESI DR2 halo stars.
Our samples contain more than 4300 RRL and 4500 BHB stars with Galactocentric radii between 10 and 80~kpc.
Although more than 90\% of the stars lie within 40~kpc,
approximately 500 stars of each tracer lie beyond this radius,
providing an unprecedented sample of distant halo stars with 6D phase-space information.

A principal advantage of \nimble\ is that it does not assume parametric forms for the velocity-dispersion profiles or for the resulting mass profile.
Both \nimble-A and \nimble-B infer the intrinsic radial and tangential velocity-dispersion profiles while accounting for observational uncertainties.
\nimble-A additionally reconstructs the tracer density profile from the same data,
whereas \nimble-B adopts externally measured tracer density profiles and explicitly models a velocity-outlier population.
The two implementations therefore provide complementary realizations of the same underlying spherical Jeans methodology.

An important component of this work is the validation of both methods using 48 realistic AuriDESI mock catalogs,
comprising RRL and BHB samples drawn from six Auriga MW analogs viewed from four different solar positions.
These mocks reproduce the DESI footprint, selection functions,
and observational uncertainties while retaining the spatial substructure and departures from equilibrium present in cosmological stellar halos.
Averaged over halos and viewing directions,
both implementations recover the enclosed mass at 80~kpc with only small biases:
\nimble-B underestimates the true mass by 4.3\% for BHB and 3.3\% for RRL,
whereas \nimble-A underestimates it by 6.9\% for BHB and
overestimates by 3.8\% for RRL.
The scatter among halos is approximately 10\%,
indicating that both implementations recover the mass reliably in an ensemble sense.

The mock tests also reveal an important limitation of spherical Jeans modeling. For an individual halo, the inferred mass can vary appreciably with viewing direction, tracer population, and details of the implementation, even when the ensemble-averaged biases are small. The AuriDESI halos contain realistic spatial asymmetries, substructure, and departures from dynamical equilibrium, all of which violate the assumptions underlying the spherical Jeans equation. Consequently, increasing the number of tracer stars does not by itself eliminate the uncertainty in the inferred mass. As statistical uncertainties decrease, deviations from spherical symmetry and equilibrium, together with choices in the treatment of tracer density and velocity outliers, become increasingly important components of the error budget.

The tracer-density profile is a particularly important source of sensitivity. \nimble-A generally recovers the underlying tracer density $\nu(r)$ well in the mocks, typically to better than $\sim25\%$, but its logarithmic gradient $d\ln\nu/d\ln r$ is substantially more difficult to determine. Since it is the gradient rather than $\nu(r)$ itself that enters directly into the Jeans equation, relatively small-scale structure in the inferred density profile can produce appreciable changes in the recovered mass. This helps explain some of the differences between \nimble-A, which determines the density profile internally, and \nimble-B, which adopts smooth externally measured profiles. More generally, our results emphasize that accurate characterization of the tracer density distribution is as important as accurate measurement of the velocity moments for Jeans-based mass estimates.

When applied to the DESI data, both tracers and both implementations yield strongly radially anisotropic stellar-halo velocity distributions,
with $0.54\lesssim\beta\lesssim0.85$ over much of the radial range considered here.
These values are broadly consistent with previous measurements of the MW stellar halo \citep[e.g.,][]{Bird:2019} and with expectations from cosmological hydrodynamical simulations \citep{Loebman:2018, Forouhar_Moreno:2025}. The agreement between the independently selected BHB and RRL samples is particularly useful because their distance estimates, selection functions, and spatial distributions differ substantially.

The enclosed-mass profiles inferred from the four tracer--method combinations are not identical.
The \nimble-A RRL result gives the highest mass,
while the \nimble-A BHB and the two \nimble-B estimates are more closely clustered.
Combining the posterior constraints from both methods and both tracers gives

\begin{equation}
 M(<80\,{\rm kpc}) =
 6.41^{+0.59}_{-0.53}\times10^{11}\,M_\odot.
\end{equation}
Fitting the enclosed-mass profiles with a Galactic mass model and extrapolating to the virial radius gives
\begin{equation}
 M_{200{\rm c}} =
 1.49^{+0.35}_{-0.30}\times10^{12}\,M_\odot.
\end{equation}
Within 50~kpc, the joint profile and the two BHB estimates and the \nimble-B RRL estimate agree well with previous measurements based on halo stars.
The \nimA{} RRL estimate is  clearly in tension and we attribute this primarily to the difficulty in recovering the slope of the tracer density profile.
Without the \nimA{} RRL result the joint enclosed masses drop to $M(<80\,{\rm kpc}) =
6.24^{+0.69}_{-0.59}\times10^{11}\,M_\odot$ and $M_{200{\rm c}} = 1.16^{+0.33}_{-0.27}\times10^{12}\,M_\odot$ respectively.

At larger radii our estimates tend toward the upper end of recent measurements, although they remain consistent with them within the uncertainties.

The comparison between the four measurements is at least as informative as the precision of their combination.
Individual estimates of $M_{200{\rm c}}$ span approximately $0.81$--$1.79\times10^{12}\,M_\odot$, despite being derived from the same survey and closely related dynamical methods.
The AuriDESI experiments show that differences of this kind are not unexpected: even closely related methods applied to different tracer populations and viewing directions can yield appreciably different masses for the same underlying halo. The dispersion among the DESI estimates (especially within 50~kpc where the sample is large) should therefore not simply be interpreted as statistical noise, but as evidence of the systematic uncertainty inherent in inferring a global MW mass from a structured and incompletely phase-mixed stellar halo.

Historically, estimates of the MW virial mass have spanned roughly a factor of four, from $\sim0.5$ to $2\times10^{12}\,M_\odot$. The substantially tighter constraints obtained here reflect in part the enormous increase in the quantity and quality of halo phase-space data provided by Gaia and DESI. At the same time, our mock tests indicate that further improvements in precision will increasingly require improvements in methodology rather than simply larger samples. In particular, realistic mock catalogs are essential for quantifying biases associated with disequilibrium and spatial asymmetry, while robust treatment of tracer-density gradients, velocity outliers, and survey selection functions is necessary to prevent relatively small differences in modeling choices from dominating the inferred mass.

The DESI stellar survey will continue to increase the number of distant halo tracers and improve the sampling of the outer MW. Together with increasingly realistic cosmological mocks and complementary dynamical methods, these data should make it possible not only to reduce the uncertainty on the MW mass profile, but also to identify and quantify the departures from the idealized assumptions of spherical equilibrium that now appear to constitute one of the principal limitations on its precision.

\CHECK{One important factor that has not been accounted for in this work is the effect of the LMC on the kinematics and spatial density distribution of tracer stars and the impact of it perturbation on the estimates of the the MW mass.
The  resulting reflex motion of the inner MW relative to the outer halo has been detected observationally as a dipole in the line-of-sight velocities of halo stars beyond $\sim 40$~kpc \citep{Petersen_Penarrubia:2021, Erkal:2021, Bystrom:2025}. The perturbation to velocities of halo stars can cause mass estimates of the MW obtained with equilibrium dynamical models to be biased high by 15-50\%  \citep{Erkal:2020} but the bias can be reduced if the mean reflex
motion is accounted for. Recent works have attempted to correct for the LMC perturbation, by applying corrections to stellar velocities calibrated using simulations \citep{Deason:2021}, orbit-rewinding methods \citep{Correa:22}, and simulation-based inference incorporating the mean velocities and velocity dispersions of outer-halo stars \citep{Brooks:2026}. The magnitude of the bias depends on the radial range and spatial distribution of the tracers. Although our analysis is restricted to Galactocentric radii of 10–80 kpc, where the effects may be smaller than at larger radii, the LMC perturbation is not explicitly included in either NIMBLE implementation. Furthermore, our AuriDESI mock catalogues do not include an analogous recent perturbation by a massive satellite. Consequently, the systematic uncertainties estimated from these mocks do not capture the effects of the LMC on our inferred MW mass profile. This will be addressed in future.}

\section*{Acknowledgments}
MV is supported by NASA ATP grant 80NSSC24K0938 and NSF grant 2510879. She gratefully acknowledges Eugene Vasiliev's significant contributions to the original implementation of \nimble\ and useful discussions on methodology during the course of this work. We thank Sarah Bird for sharing anisotropy data. AHR was supported by a fellowship funded by the Wenner-Gren Foundations (Wenner-Gren Stiftelserna), a Research Fellowship from the Royal Commission for the Exhibition of 1851, and by the Science \& Technology Facilities Council (STFC) through grant ST/T000244/1. SK acknowledges support from the Science \& Technology Facilities Council (STFC) grant ST/Y001001/1. GEM acknowledges support from the Dutch Research Council (NWO) through the Veni grant VI.Veni.252.355. GEM also acknowledge financial support from Natural Sciences and Engineering Research Council of Canada (NSERC) through grant RGPIN-2022-04794.

This material is based upon work supported by the U.S. Department of Energy (DOE), Office of Science, Office of High-Energy Physics, under Contract No. DE–AC02–05CH11231, and by the National Energy Research Scientific Computing Center, a DOE Office of Science User Facility under the same contract.
Additional support for DESI was provided by the U.S. National Science Foundation (NSF), Division of Astronomical Sciences under Contract No. AST-0950945 to the NSF’s National Optical-Infrared Astronomy Research Laboratory; the Science and Technology Facilities Council of the United Kingdom; the Gordon and Betty Moore Foundation; the Heising-Simons Foundation; the French Alternative Energies and Atomic Energy Commission (CEA); the National Council of Humanities, Science and Technology of Mexico (CONAHCYT); the Ministry of Science, Innovation and Universities of Spain (MICIU/AEI/10.13039/501100011033), and by the DESI Member Institutions: \url{https://www.desi.lbl.gov/collaborating-institutions}.
Any opinions, findings, and conclusions or recommendations expressed in this material are those of the author(s) and do not necessarily reflect the views of the U. S. National Science Foundation, the U. S. Department of Energy, or any of the listed funding agencies.

The authors are honored to be permitted to conduct scientific research on I'oligam Du'ag (Kitt Peak), a mountain with particular significance to the Tohono O’odham Nation.

This research made use of \href{https://arxiv.org/}{arXiv.org} and NASA's Astrophysics Data System for bibliographic information.

\section*{Author Contributions}
MV led the development, validation and application of \nimble-A,
and wrote the majority of the paper.
TC led the development, validation and application of \nimble-B and the $\mtwo$ analysis,
and contributed to the paper.
NR wrote the original version of \nimble. AR constructed the AuriDESI mocks. SK wrote RVSpecfit the spectroscopic pipeline that was used to derive radial velocities for all DESI stars. JN assisted with writing the manuscript. GM corrected the line-of-sight velocities of DESI DR2 RRL for radial pulsations and assembled the distance catalog. AB constructed the DESI DR2 BHB catalog. All  other authors assisted with various aspects of the work of the DESI collaboration. All authors read and commented on the manuscript.


\paragraph{Facilities} 
Mayall (DESI), Gaia, Blanco (DECAM)


\section*{Software} 
{AGAMA \citep{Vasiliev:2018},
NumPy \citep{harris2020array}, 
SciPy \citep{Scipy}, 
Astropy \citep{Astropy:2022}, 
emcee \citep{emcee}, 
matplotlib \citep{Matplotlib}
ChatGPT, GPT-5.5} \citep{chatgpt2026}.

Use of large language models (LLMs) in this work was governed by internal DESI Collaboration policy that emphasizes disclosure and ultimate responsibility of the scientist. Individual authors used LLM-based tools to assist in the following tasks: code generation, code optimization, code debugging, and proofreading manuscript text. Authors checked and validated all code generated by LLMs. LLMs used include Claude (Anthropic; Opus 5.5) and GPT (OpenAI; GPT-5, GPT-6). All scientific conclusions are the authors' own.

\section*{Data Availability}
In compliance with the DESI data management plan all data shown in the figures in this paper are available on Zenodo at: {\url{ https://zenodo.org/records/24124352}}. The AuriDESI mock data used in this paper is described in \citep{Riley:2026auridesi} and the  mock tracer catalogs used in this work are available on Zenodo:
{\url https://doi.org/10.5281/zenodo.23599247}.


\bibliography{main.bib}{}
\bibliographystyle{aasjournalv7}

\begin{appendix}
\label{appendix}
\section{A. \nimble-A Formalism}
\label{app:method_nimbleA}

Both versions of \nimble\ model the halo tracer population as spherically symmetric uncorrelated Gaussian distribution of velocity $\mathbf{v}=(v_r,v_\theta,v_\phi)$,
depending only on the galactocentric radius:
\begin{equation}
f(\mathbf{v}\mid r) =
\mathcal{N}\!\big(\mathbf{v}\,\big|\,\boldsymbol{\overline{v}}(r),\,\boldsymbol{\Sigma}(r)\big),
\label{eq:pint}
\end{equation}
specified by two dispersion profiles (since spherical symmetry requires that $\sigma_\theta = \sigma_\phi = \sigma_{\rm Tan}$).

\begin{equation}
% \boldsymbol{\Sigma}(r) = \mathrm{diag}\!\big(\sigr^2(r),\,\sigma_\theta^2(r),\,\sigma_\phi^2(r)\big),
\boldsymbol{\Sigma}(r) = \mathrm{diag}\!\big(\sigr^2(r),\,\sigt^2(r),\,\sigma_{\mathrm{Tan}}^2(r)\big),
\label{eq:Sigma_int}
\end{equation}
and three streaming-velocity profiles
\begin{equation}
\boldsymbol{\overline{v}}(r) = \big(\overline{v}_r(r),\,\overline{v}_\theta(r),\,\overline{v}_\phi(r)\big).
\end{equation}
Non-zero mean components allow for residual rotation or net radial motion in the halo. \nimble-A assumes these streaming motions to be absent ($\overline{v}_r=\overline{v}_\theta =\overline{v}_\phi=0$) but \nimble-B models them explicitly as splines in $\ln r$.

Appendix~\ref{app:method_nimbleB} describes the construction of the kinematic likelihood function and the kinematic error covariance matrix used by \nimble-B. The kinematic model follows the same basic formalism.

\subsection{A.1 Spatial Density Normalization}
\label{app:density_norm}

\nimble-A simultaneously infers the kinematic dispersion profiles $\sigma_r(r)$, $\sigma_{\rm Tan}(r)$ and tracer-density profile $\nu(r)$. A key challenge in inferring the density profile from a tracer sample with a complex selection function is correctly normalizing the spatial likelihood over the survey volume. We describe this normalization below.

We use $d$ for heliocentric distance and $r$ for Galactocentric spherical radius and first transform observed equatorial coordinates $\alpha, \delta$ and associated proper motions $\mu_\alpha, \mu_\delta*$ to galactic coordinates ($l, b, \mu_l, \mu_b$) using the Galactic frame  transformation from the \texttt{AGAMA} galactic dynamics toolbox \citep{vasiliev_19_agama}\footnote{The Solar coordinates in the version of \texttt{AGAMA} used here are identical to those in Astropy v7.0.0}. We denote the sky position  as $\Omega(l,b)$.

\nimble-A models the three-dimensional tracer density $\nu(r)$ non-parametrically with a spline in $\ln\nu$ as a function of $\ln r$. We initially define an unnormalized profile $\tilde{\nu}(r)$ and normalize it over the volume that could be occupied by the  observed sample.

For each star $j$ in the parent sample, its catalog distance
$d_{{\rm obs},j}$ gives an inferred
absolute magnitude
\begin{equation}
    M_{{\rm abs},j}
    =
    G_{{\rm dered},j}
    -
    \mu(d_{{\rm obs},j}),
    \label{eq:A_Mabs}
\end{equation}
where
\begin{equation}
    \mu(d)
    =
    5\log_{10}\left(\frac{d}{\mathrm{kpc}}\right)+10
    \label{eq:A_DM}
\end{equation}
is the distance modulus and $G_{{\rm dered},j}$ is the de-reddened $G$-band magnitude. The  uncertainty in $M_{{\rm abs},j}$ is approximated as
\begin{equation}
    \sigma_{M,j}
    =
    \frac{5}{\ln 10}
    \frac{\sigma_{d,j}}{d_{{\rm obs},j}},
    \label{eq:A_Merr}
\end{equation}
where the star's distance uncertainty is $\sigma_{d,j}$.

The probability that star $j$, if placed at heliocentric distance $d$, satisfies the apparent-magnitude limits
$G_{\min}<G<G_{\max}$ is
\begin{equation}
%\begin{split}
P_j(d)=\frac{1}{2}\Bigg[\mathrm{erf}\left(
\frac{G_{\max}-A_{G,j}-M_{{\rm abs},j}-\mu(d)}
{\sqrt{2}\sigma_{M,j}}
\right)-\mathrm{erf}\left(
\frac{G_{\min}-A_{G,j}-M_{{\rm abs},j}-\mu(d)}
{\sqrt{2}\sigma_{M,j}}
\right)
\Bigg],
\label{eq:A_magselection}
%\end{split}
\end{equation}
where $A_{G,j}$ is the $G$-band extinction along the sightline. $P_j(d)$ is therefore a magnitude-selection probability, not a probability density in distance. The index $j$ is required because the inferred absolute magnitude, its uncertainty, and extinction differ from star to star and are not assumed to be constant as in \citet{Rehemtulla:2022}, which is what enables us to model both BHBs and RRL with the same framework.

In heliocentric coordinates the volume element is
\begin{equation}
    \diff V=d^2\,\diff d\,\diff\Omega
       =d^3\,\diff \ln(d)\,\diff\Omega .\footnote{Upright $\diff$ denotes the derivative while $d$ denotes heliocentric distance.}
    \label{eq:A_volume}
\end{equation}

The normalization of the density profile must account for the irregular angular footprint, the spatially varying survey completeness, and the apparent-magnitude selection. We denote the probability that a tracer at sky position ${\mathbf \Omega}$ and apparent magnitude $G$ enters the observed sample by $p_{\rm obs}({\mathbf \Omega},G)$. As described in Section 2.1, the selection functions differ for RRL and BHB stars. For BHBs, the DESI completeness is modeled as a function of sky position, $p_{\rm obs,BHB}(\Omega)$. For RRL, we use the product of the DESI completeness and the Gaia RRL selection function, $p_{\rm obs,DESI}(\Omega)
p_{\rm obs,Gaia}(\Omega,G)
$. Since the DESI RRL and BHB targeting criteria are different the DESI completeness is computed differently for the two populations \citep[for details see,][]{DESI:2026mwmass}.

The Gaia selection function is evaluated using the completeness maps described in Section 2.1, accounting for both angular and apparent-magnitude dependence.

Rather than explicitly integrating over the angular footprint (as in Rehemtulla et al. 2022), we evaluate the angular integral using importance sampling. We use the observed sky positions $\Omega_j=(l_j,b_j)$ of the parent tracer sample as angular samples and estimate the corresponding proposal density $q(\Omega)$ from their angular distribution.

For each parent-sample sightline, the radial integral of the unnormalized tracer-density profile $\tilde{\nu}$ is
\begin{equation}
I_j =
\int
\tilde{\nu}[r(\Omega_j,d)] \,
P_j(d) \,
p_{\rm obs}[\Omega_j,G_j(d)]
d^3 \,
\diff(\ln d) \,
\label{eq:norm_integral}
\end{equation}
where $P_j(d)$ is the magnitude-selection probability defined in equation~\ref{eq:A_magselection}, and $G_j(d)$ is the apparent magnitude a star would have if placed at heliocentric distance $d$. The factors $P_j(d)$ and $p_{\rm obs}(\Omega_j,G_j(d))$ represent distinct selection effects: the former imposes the apparent-magnitude limits, while the latter describes the completeness of the tracer sample within the survey selection. For RRL, the selection probability is evaluated at each distance along the sightline, allowing the completeness to vary with apparent magnitude. For BHBs, the completeness is independent of distance in this approximation and can therefore be taken outside the radial integral.

The integration is restricted to distances for which the corresponding Galactocentric position lies within the radial range of the analysis and outside any spatially masked regions, including the Sagittarius stream exclusion region.

The survey-volume normalization is then estimated as

\begin{equation}
\mathcal{N} \simeq
\frac{1}{N_{\rm norm}}
\sum_{j=1}^{N_{\rm norm}}
\frac{I_j}{q(\Omega_j)}.
\end{equation}

Here, $N_{\rm norm}$ is the number of parent-sample sightlines used in the normalization. The factor $1/q(\Omega_j)$ corrects for the non-uniform angular sampling of the survey footprint, while the selection probability within $I_j$ accounts for the survey completeness. %For BHBs, this expression is equivalent to evaluating $p_{\rm obs,BHB}(\Omega_j)$ outside the radial integral, whereas for RRL the completeness must be evaluated within the integral because of its magnitude dependence.

\begin{figure*}[t]
\begin{center}
\includegraphics[trim= 0pt 5pt 0pt 0pt, clip, width=0.9\textwidth]{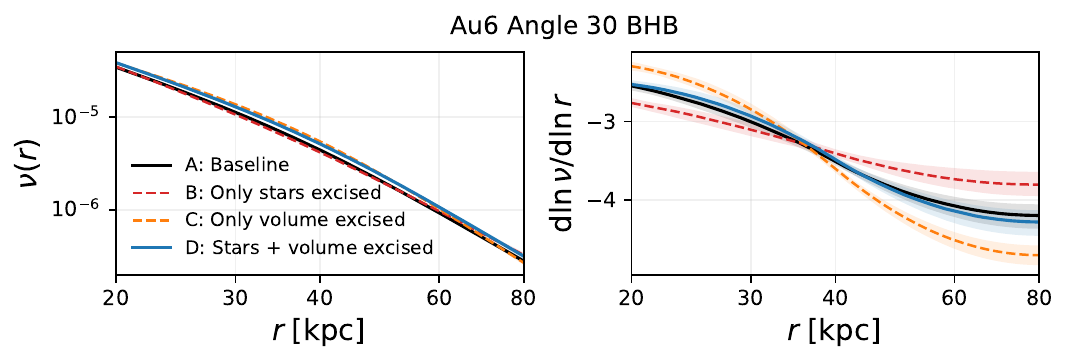}
\end{center}
\caption{
Validation of the Sagittarius (Sgr) stream excision using the AuriDESI BHB mock for halo Au06, viewed at $30^\circ$. The left and right panels show the inferred tracer-density profiles and their logarithmic slopes, respectively. The baseline (A, black) retains both stars and normalization volume in the geometrically defined Sgr region. Removing only the stars (B, red dashed) or only the corresponding volume (C, orange dashed) produces substantial systematic changes in the inferred density slope. In contrast, consistently excising both stars and volume (D, blue) yields results in good agreement with the baseline. Shaded regions indicate the 68\% posterior credible intervals.}
% Fig made with /python_code/sgr_exclusion_test.ipynb using data: /results/auridesi/Sgr_removal_test_31a_bhb
\label{fig:sgr_test}
\end{figure*}

 Finally, the normalized density profile is given by,
\begin{equation}
    \nu(r)=\frac{\tilde{\nu}(r)}{\mathcal N}.
    \label{eq:A_normdens}
\end{equation}

\subsection{A.2 Validation of Sagittarius Stream Exclusion}
\label{app:sgr_exclusion}

We tested the consistency of the Sagittarius (Sgr) stream excision in the spatial normalization using the AuriDESI mocks. In these mocks, stars associated with accreted progenitors having stellar masses $>10^8\msun$ are removed by tracing each mock star's parent particle to its progenitor satellite \citep{Riley:2025a}. Consequently, the mocks contain no Sgr analog, although stars may still lie within the geometrically defined Sgr exclusion region. We performed four tests and show results for BHB mock for halo Au06-30  (Fig.~\ref{fig:sgr_test}):
\begin{itemize}
\item {\bf Run A (black solid):} Baseline, with neither stars nor normalization volume excised (default for AuriDESI).
\item {\bf Run B (red dashed):} Excise stars within the Sgr region, but retain the associated volume.
\item {\bf Run C (orange dashed):} Excise the Sgr volume, but retain stars within that region.
\item {\bf Run D (blue solid):} Excise both stars and normalization volume, as in the analysis of the DESI data.
\end{itemize}
Because the mocks contain no Sgr analog, we expect the consistently excised sample (Run D) to yield density profiles similar to those obtained without any excision (Run A), apart from differences arising from the reduced sample size and spatial coverage. Figure~\ref{fig:sgr_test} confirms this expectation: the inferred tracer-density profiles (left panel) and logarithmic slopes (right panel) for Runs A and D agree within their respective 68\% credible intervals over the radial range examined. In contrast, inconsistent excision (Runs B and C) produces substantial systematic differences in the inferred density slopes, particularly at large radii. The same qualitative behavior is found for  mocks from other AuriDESI halos and viewing positions. These results validate the procedure for exclusion of the Sgr region in \nimble-A and indicate that its implementation is unlikely to be responsible for the differences between the \nimble-A and \nimble-B results.

\subsection{A.3 Spatial and kinematic likelihood}
\label{app:nimbleA_likelihood}

For each star we observe a sky position $\Omega_i$, heliocentric distance $d_i$, line-of-sight velocity $v_{{\rm los},i}$, and proper motions. Because the distance is uncertain, \nimble-A generates $N_{\rm samp}$ realizations $d_{ik}$ from the distance-error distribution of each star (assuming it is Gaussian). For every realization we compute $r_{ik}=r(\Omega_i,d_{ik})$ and recompute the transformation between the Galactocentric spherical velocity components and the observable
line-of-sight and proper motion components.

The spatial likelihood density for realization $k$ of star $i$ is
\begin{equation}
    {\cal L}_{{\rm dens},ik}
    = \nu(r_{ik})\, d_{ik}^3 \, p_{{\rm obs},i},
\label{eq:A_Ldens}
\end{equation}
where $p_{{\rm obs},i}$ is the catalog completeness associated with the observed sky position and apparent magnitude of star $i$.  The factor $d_{ik}^3$ is the Jacobian associated with expressing the spatial likelihood per unit $d(\ln d)\, d\Omega$.

The treatment of completeness in the likelihood and in the survey-volume normalization is consistent with their different roles. For each observed star, the selection probability is evaluated at its observed properties. In the normalization, however, the selection probability must be integrated over the possible positions and apparent magnitudes of stars within the survey volume. Consequently, the RRL completeness is evaluated as a function of distance in equation~\ref{eq:norm_integral}, whereas the BHB completeness depends only on sky position.

For the kinematic likelihood we denote the observed velocity vector by $\mathbf{u}$. The intrinsic covariance is similar to that given in Equation~(\ref{eq:Sigma_int})  and is projected into the observable coordinates for each distance realization and combined with the measurement covariance to give
$\boldsymbol{\Lambda}_{ik}$ (see Appendix~\ref{app:method_nimbleB}, eqs.~\ref{eq:Cx_prop}-\ref{eq:Lambda}.) The kinematic likelihood  may be written as
\begin{equation}
    {\cal L}_{u,ik}
    =
    {\cal N}\left(
       \mathbf{u}_i
       \mid
       \mathbf{u}_{0,ik},
       \boldsymbol{\Lambda}_{ik}
    \right),
    \label{eq:A_Lkin}
\end{equation}
where $\mathbf{u}_{0,ik}$  is the expected heliocentric observed velocity vector of a star with zero mean velocity in the Galactocentric frame.The non-zero value of $\mathbf{u}_{0,ik}$ accounts for the solar reflex motion.

The full likelihood for star $i$ is obtained by marginalizing over its
distance uncertainty,
\begin{equation}
    {\cal L}_i
    \simeq
    \frac{1}{N_{\rm samp}}
    \sum_{k=1}^{N_{\rm samp}}
    {\cal L}_{u,ik}\,
    {\cal L}_{{\rm dens},ik},
    \label{eq:A_full_like}
\end{equation}
and the total log-likelihood is
\begin{equation}
    \ln{\cal L}
    =
    \sum_i \ln{\cal L}_i .
    \label{eq:A_total_like}
\end{equation}

\subsection{A.4 Spline model and inference}
\label{app:nimbleA_fitting}

\nimble-A represents $\ln\nu(r)$, $\ln\sigma_r(r)$, and $\ln\sigma_{\rm Tan}(r)$ using splines in $\ln r$. Although the knot positions can be specified individually, we found that logarithmically spaced knots in $r$ were preferred by the Akaike Information Criterion \citep[AIC;][]{Akaike:1974} and Bayesian Information Criterion \citep[BIC;][]{Schwarz:1978}. The numbers of density ($n_\nu$) and velocity-dispersion ($n_\sigma$) knots are allowed to vary independently and were selected separately for different datasets to accommodate differences in their radial distributions. We tested several knot configurations to provide sufficient flexibility to describe the data while avoiding overfitting and maintaining smooth, physically plausible profiles. The preferred configurations were selected by minimizing AIC and BIC, which balance goodness of fit against model complexity.

For the AuriDESI mocks, we performed the knot-selection tests using halo Au06 viewed at $30^\circ$, finding that $n_\nu=4$ and $n_\sigma=5$ were preferred. Since the AuriDESI halos have similar radial distributions, we adopted this same configuration for all halos and viewing angles to avoid tuning the model to individual realizations. For the DESI samples, we tested $n_\nu, n_\sigma=4$, 5, 6, 7. We found that five density knots and five velocity dispersion knots were preferred for the DESI BHB sample while for the DESI RR Lyrae sample, four density knots and five velocity dispersion knots were preferred. Thus, the final configurations are $(n_\nu,n_\sigma)=(4,5)$ for AuriDESI and DESI RR Lyrae, and $(5,5)$ for DESI BHB.

The model parameters are the spline amplitudes at the radial knots. Because the overall amplitude of the tracer-density profile is arbitrary before normalization, the amplitude of the innermost density knot is held fixed. The fitted-density model therefore has $(n_{\nu}-1) + 2n_{\sigma}$ parameters. The density profile is normalized according to Equation~(\ref{eq:A_normdens}). %As in \nimble-B, an external tracer-density profile may alternatively be supplied, in which case only the $2n_{\sigma}$ velocity-dispersion parameters are fitted. 

We use $N_{\rm samp}=50$ Monte Carlo realizations per star. The same realizations are used for the spatial and kinematic terms, thereby propagating distance uncertainties into the Galactocentric positions, the velocity projection, and the spatial density simultaneously.

We adopt uniform priors on the logarithmic velocity-dispersion amplitudes corresponding to $20 < \sigma_r,\sigma_{\rm Tan} < 500~{\rm km\,s^{-1}}$. The tracer-density profile is required to decrease with radius, and models for which the Jeans-equation-inferred enclosed mass profile is non-positive or decreases with radius are rejected. The posterior distribution is sampled using the affine-invariant ensemble sampler \texttt{emcee} \citep{emcee}, initialized near the maximum-likelihood solution obtained with a preliminary Nelder--Mead optimization \citep{Nelder1965}. At each MCMC step, the likelihood function evaluates 3 splines and the marginalized likelihood of the full tracer sample. The MCMC sampler is evolved for 10000 steps  with the first 1000 steps discarded for burn-in. The resulting posterior chains are used to compute the median model profiles and the associated posterior distributions are used to estimate the 16th-84th percentile credible intervals. 

The resulting posterior samples provide the profiles $\nu(r)$, $\sigma_r(r)$, and $\sigma_{\rm Tan}(r)$. Because the mean streaming velocities are fixed to zero in \nimble-A, the second moments used for computing the velocity anisotropy $\beta$ are simply $\overline{v_r^2}=\sigma_r^2$ and $\overline{v_\theta^2} = \overline{v_\phi^2} = \sigma_{\rm Tan}^2$. These profiles (or their gradients) are substituted into Equation~(\ref{sph_jeans_eq}) to obtain the enclosed mass profile.

%\subsection{Choice of kinematic knots}
%We tested the sensitivity of the inferred kinematic profiles to the number and placement of the velocity-dispersion spline knots while holding the tracer-density representation fixed at four knots. Increasing the number of velocity-dispersion knots from four, at $r=(10,20,40,80)$ kpc, to five produced a substantial improvement in the maximum log-likelihood, $\Delta\ln{\cal L}=18.1$, for two additional free parameters (one each for $\sigr$ and $\sigt$). This improvement is sufficient to favor the five-knot model under both the Aikake Information Criterion (AIC) and the Bayesian Information Criterion (BIC). We adopted five knots at $r=(10,20,28.3,40,80)$ kpc, where the additional knot at 28.3 kpc logarithmically bisects the 20–40 kpc interval, providing increased flexibility without selecting its location based on the recovered kinematic profile. Adding a sixth knot at 56.6 kpc, which similarly bisects the 40–80 kpc interval, yielded a considerably smaller improvement, $\Delta\ln{\cal L}=6.4$, despite adding two further parameters; the six-knot model is disfavored relative to the five-knot model by the BIC. Moreover, the additional outer degree of freedom produces a poorly constrained outer tangential-dispersion profile. We therefore adopt five velocity-dispersion knots as a compromise between sufficient flexibility to describe the data and avoiding poorly constrained structure in the outer halo.

\section{B. \nimble-B Formalism}
\label{app:method_nimbleB}

%Similar to \nimble-A, \nimble-B models the halo tracer population as spherically symmetric uncorrelated Gaussian distribution of velocity  
%$\mathbf{v}=(v_r,v_\theta,v_\phi)$,
%depending only on the galactocetric radius $r$ as in (eq~\ref{eq:pint})
%\begin{equation}
%f(\mathbf{v}\mid r) =
%\mathcal{N}\!\big(\mathbf{v}\,\big|\,\boldsymbol{\mu}(r),\,\boldsymbol{\Sigma}(r)\big),
%\label{eq:pint}
%\end{equation}
%specified by two dispersion profiles entering the diagonal covariance given by eq.~\ref{eq:Sigma_int}. 
%\begin{equation}
% \boldsymbol{\Sigma}(r) = \mathrm{diag}\!\big(\sigr^2(r),\,\sigma_\theta^2(r),\,\sigma_\phi^2(r)\big),
%\boldsymbol{\Sigma}(r) = \mathrm{diag}\!\big(\sigr^2(r),\,\sigt^2(r),\,\sigma_{\mathrm{Tan}}^2(r)\big),
%\label{eq:Sigma_int}
%\end{equation}
\nimble-B adopts the intrinsic velocity model defined in
Equations~(\ref{eq:pint})--(\ref{eq:Sigma_int}). Unlike \nimble-A,
however, it allows the three mean Galactocentric streaming-velocity
profiles,
\begin{equation}
\overline{\mathbf v}(r)
=
\left(
\overline v_r(r),
\overline v_\theta(r),
\overline v_\phi(r)
\right),
\end{equation}
to vary with radius. These profiles, together with
$\sigma_r(r)$ and $\sigma_{\rm Tan}(r)$, are modeled as splines in
$\ln r$.
The non-zero mean $\boldsymbol{\overline{v}}(r)$ components allow for residual rotation or net radial motion in the halo.

For each star we observe a sky position $(\alpha,\delta)$, a heliocentric distance $d$, a line-of-sight velocity $v_{\rm los}$, and proper motions $(\mu_{\alpha*},\mu_\delta)$.
Given the assumed solar position and velocity, the coordinate transformation from  $\mathbf{u} = \big(v_{\rm los},\,\mu_{\alpha*},\,\mu_\delta\big)$
at fixed $(\alpha,\delta,d)$ to the Galactocentric spherical velocity $\mathbf{v}$ is then:
\begin{equation}
\mathbf{v} = \mathbf{R}(\alpha,\delta,d)\,\mathbf{u} + \mathbf{k}(\alpha,\delta,d),
\label{eq:x_aff}
\end{equation}
where $\mathbf{R}$ is the $3\times3$ matrix that combines the rotation between equatorial and Galactocentric spherical bases with the proper motion-to-velocity scaling $4.74\,d$ (with $d$ in $\mathrm{kpc}$
and $\mu$ in $\mathrm{mas\,yr^{-1}}$), and $\mathbf{k}$ is a constant offset accounting for the solar reflex motion.
Both $\mathbf{R}$ and $\mathbf{k}$ are computed numerically using the \texttt{Galactocentric} frame in \textsc{Astropy}.

Neglecting observation uncertainties, the likelihood of drawing a star at a given position $r$ with observed velocities $\mathbf{u}$ is then:
\begin{equation}
\mathcal{L}_{\rm u} = f(\mathbf{v}\mid r,\boldsymbol{\theta}) =
\mathcal{N}\!\big(\mathbf{v}\,\big|\,\boldsymbol{\mu}(r),\,\boldsymbol{\Sigma}(r)\big),
\qquad \mathbf{v} = \mathbf{R}\,\mathbf{u} + \mathbf{k},
\label{eq:p_v_noerr}
\end{equation}
where $\boldsymbol{\theta}$ collects all model parameters of the kinematic field.

In practice $\mathbf{u}$ is observed with Gaussian measurement uncertainties on the line-of-sight velocity and on each proper motion component,
together with a correlation $\nu_{\mu}$ between the two proper motions. We assemble the heliocentric measurement covariance
\begin{equation}
\mathbf{C}^{(u)} =
\begin{pmatrix}
\sigma_{v_{\rm los}}^2 & 0 & 0 \\
0 & \sigma_{\mu_{\alpha*}}^2 & \nu_{\mu}\,\sigma_{\mu_{\alpha*}}\sigma_{\mu_\delta} \\
0 & \nu_{\mu}\,\sigma_{\mu_{\alpha*}}\sigma_{\mu_\delta} & \sigma_{\mu_\delta}^2
\end{pmatrix},
\end{equation}
which propagates linearly through equation~(\ref{eq:x_aff}) to the Galactocentric basis,
\begin{equation}
\mathbf{C}^{(v)} = \mathbf{R}\,\mathbf{C}^{(u)}\,\mathbf{R}^{\mathsf{T}}.
\label{eq:Cx_prop}
\end{equation}
The total covariance entering the per-star kinematic likelihood combines $\mathbf{C}^{(v)}$ with the intrinsic dispersion of equation~(\ref{eq:Sigma_int}),
\begin{equation}
\boldsymbol{\Lambda}(r) = \boldsymbol{\Sigma}(r) + \mathbf{C}^{(v)},
\label{eq:Lambda}
\end{equation}
so that the kinematic likelihood of equation~(\ref{eq:p_v_noerr}) generalizes to
\begin{equation}
\mathcal{L}_{\rm u} = 
\mathcal{N}\!\big(\mathbf{v}\,\big|\,\boldsymbol{\mu}(r),\,\boldsymbol{\Lambda}(r)\big),
\qquad \mathbf{v} = \mathbf{R}\,\mathbf{u} + \mathbf{k},
\label{eq:Lu_err}
\end{equation}

Using a fixed external density profile, and assuming that the selection function is independent of velocity and distance the dependence on the density profile is given as:
\begin{equation}
\mathcal{L}_{\rm dens} \propto \nu_{\rm ext}(r)\, d^3,
\end{equation}
and full likelihood for each star is then
\begin{equation}
\mathcal{L}_i = \left\langle \mathcal{L}_{\rm u}\, \mathcal{L}_{\rm dens} \right\rangle_{\rm samples},
\end{equation}

\subsection{B.1 Outlier Component}
\label{app:outlier}
The smooth Gaussian halo model of equation~(\ref{eq:pint}) is unable to model stars from different populations (such as bulge and disc stars and small radii),
high velocity stars,
and catastrophic  observational outliers.
To prevent these from biasing the inferred dispersions,
we extend the per-star likelihood to a two-component mixture in which a fraction $\lambda_{\rm out}$ of the sample is described by a fixed broad Gaussian centered at zero,
\begin{equation}
f_{\rm out}(\mathbf{v}) =
\mathcal{N}\!\big(\mathbf{v},\big|\,\mathbf{0},\,
\mathbf{C}^{(x)}_{n,m} + \sigma_{\rm out}^2\,\mathbf{I}\big).
\label{eq:pout}
\end{equation}
Where $\sigma_{\rm out} = 600\ \mathrm{km\,s^{-1}}$, a value broad enough to remain well outside the wings of the main component at all radii in the sample.
Our results are not sensitive to this parameter choice.

The total velocity likelihood is then written as:

\begin{equation}
\mathcal{L}_{\rm u} = \left(1-\lambda_{\rm out}\right)f(\mathbf{v}\mid r,\boldsymbol{\theta})  + \lambda_{\rm out} f_{\rm out}(\mathbf{v})
\end{equation}
and $\lambda_{\rm out}$ is another parameter to fit over.

\subsection{B.2 Fitting}
\label{sec:fitting}

Knots are placed every 500 stars, with outer knots placed at $5\mathrm{kpc}$ and $100\mathrm{kpc}$ beyond the data;
typically giving $\sim10$ knots.
This concentrates resolution where the data are most informative and naturally widens intervals at large radii where the density of tracers falls off.

We adopt independent uniform priors on the spline knot values with bounds:
\begin{equation}
\boldsymbol{\theta}^{\sigma}_i \in [\ln\sigma_{\min},\ln\sigma_{\max}]^{K},
\qquad
\boldsymbol{\theta}^{\mu}_i \in [-\mu_{\max},+\mu_{\max}]^{K},
\end{equation}
with $\sigma_{\min}=5\ \mathrm{km\,s^{-1}}$, $\sigma_{\max}=400\ \mathrm{km\,s^{-1}}$, and $\mu_{\max}=50\ \mathrm{km\,s^{-1}}$. The outlier fraction is given a weakly informative
\CHECK{\begin{equation}
\lambda_{\rm out} \sim \mathrm{Beta}(\alpha,\beta),
\qquad \alpha\ll\beta,
\end{equation}
prior, with  $\alpha=1$, $\beta=500$}, roughly expecting that 1 in 500 stars are outliers.
This corresponds to a prior mean of $\sim$\,0.2\% and a long upper tail,
but our results are not sensitive to these parameters.

Velocity dispersions in a gravitationally bound halo are expected to decline or flatten with increasing galactocentric radius.
We encode this as a weak one-sided prior on the log-slope of each dispersion spline,
evaluated on a uniform grid of $N_{\rm pen}$ points in $\ln r$
spanning from the innermost real knot to the outer guard knot, with $\tau=0.2$:
\begin{equation}
  \ln p_{\rm decline}
  = -\sum_{j=1}^{N_{\rm pen}} \sum_{c \in \{r,\,{\rm Tan}\}}
    \frac{\bigl[\max\!\bigl(0,\;
      \tfrac{\diff\ln\sigma_c}{\diff\ln r}\big|_{r_j}\bigr)\bigr]^2}
         {2\,\tau^2}.
  \label{eq:decline_prior}
\end{equation}

Similarly, the enclosed mass $M(<r)$ implied by the Jeans equation should be non-decreasing.
We enforce this with a soft penalty on the same grid,
penalizing if the enclosed mass is less than the largest before it,
\begin{equation}
  \ln p_{\rm mono}
  = -\lambda_{\rm mono}\,
    \sum_{j} \bigl[\max_{i \le j}\ln M_i - \ln M_j\bigr]^{2},
  \label{eq:mono_penalty}
\end{equation}
where $M_j \equiv M(<r_j)$ is computed from the Jeans equation at
each grid point using the current spline values for the velocity components,
and  the pre-computed tracer density slope $\diff\ln\nu/\diff\ln r$.
 We use $\lambda_{\rm mono}=1.2\times10^6$.

The joint posterior over $(\boldsymbol{\theta},\lambda_{\rm out})$ is sampled with the
No-U-Turn Sampler \citep[NUTS;][]{Hoffman:2014} as implemented in
\textsc{NumPyro} \citep{Phan:2019}.

The mean-square velocities $\overline{v_i^2}$ are the full second moments,
including both the dispersion and any streaming motion:
\begin{align}
  \overline{v_r^2}      &= \sigr^2      + \mu_r^2, \nonumber\\
  \overline{v_\theta^2}  &= \sigma_{\rm Tan}^2 + \mu_\theta^2, \label{eq:v2_components}\\
  \overline{v_\phi^2}    &= \sigma_{\rm Tan}^2 + \mu_\phi^2, \nonumber
\end{align}
where we have imposed the 2D dispersion assumption,
while their mean velocities $\mu_r$, $\mu_\theta$, $\mu_\phi$ remain independent.
The radial log-derivative required by Eq.~\eqref{sph_jeans_eq} is obtained by the chain rule,
\begin{equation}
  \frac{\diff\ln\overline{v_r^2}}{\diff\ln r}
  = \frac{2\,\sigr^2\,\dfrac{\diff\ln\sigr}{\diff\ln r}
        + 2\,\mu_r\,\dfrac{d\mu_r}{\diff\ln r}}
         {\sigr^2 + \mu_r^2},
  \label{eq:dlnv2r}
\end{equation}
where $\diff\ln\sigr/\diff\ln r$ and $d\mu_r/\diff\ln r$ are evaluated
analytically from the derivative of the cubic B-spline basis.

\section{C. Mean streaming velocities \label{app:mean_vels}}

\begin{figure}
\includegraphics[width=\columnwidth]{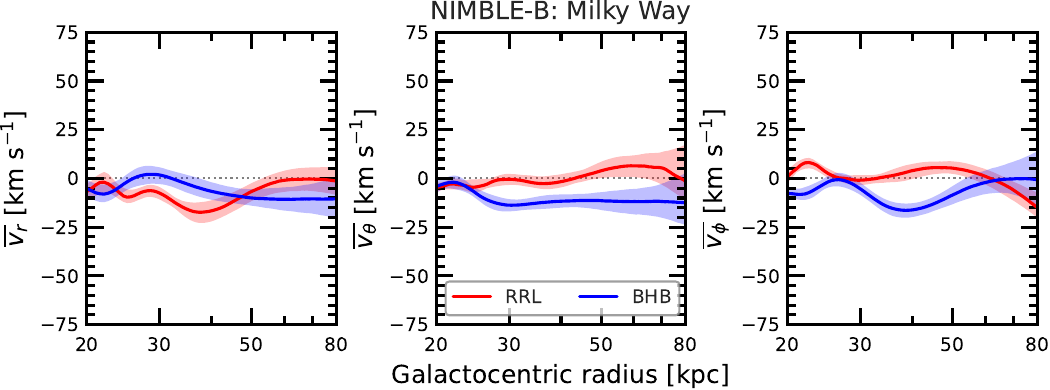}
% \end{center}
\caption{Mean streaming velocities recovered by \nimble-B for BHB and RRL for DESI-DR2 MW.}
\label{fig:MW_meanvel}
\end{figure}

\nimble-A assumes zero streaming motions for all velocity components  while \nimble-B fits B-splines to explicitly fit these quantities.
Figure~\ref{fig:MW_meanvel} shows means streaming velocities for the MW.
Both tracers show maximum absolute mean tangential streaming  velocities of $\sim 15$\kms.
This is substantially lower than the radial velocity dispersion at all radii and less than half of the tangential velocity dispersions  at most radii (see Fig.~\ref{fig:MW_beta_sig})
We find that neglecting them does not have a substantial effect on our results,
and fixing them to zero changes $M(<80 \textrm{kpc})$ by less than 2\%.

\section{D. Author Affiliations}
\label{app:affiliations}
% OJAp NIMBLE affiliations and author email appendix
% Affiliation numbering matches authors_ojap_nimble.tex.
% Include in the appropriate appendix / affiliation location.

$^{1}$ Department of Astronomy, University of Michigan, 1085 S. University Ave., Ann Arbor, MI 48109, USA, email: \texttt{mvalluri@umich.edu}\\
$^{2}$ Institute for Astronomy, University of Edinburgh, Royal Observatory, Blackford Hill, Edinburgh EH9 3HJ, UK, email:\texttt{t.callingham@ed.ac.uk}\\
$^{3}$ Department of Physics and Astronomy, Northwestern University, 2145 Sheridan Road, Evanston, IL 60208, USA\\
$^{4}$ Center for Interdisciplinary Exploration and Research in Astrophysics (CIERA), 1800 Sherman Ave., Evanston, IL 60201, USA\\
$^{5}$ NSF-Simons AI Institute for the Sky (SkAI), 172 E. Chestnut St., Chicago, IL 60611, USA\\
$^{6}$ Lund Observatory, Division of Astrophysics, Department of Physics, Lund University, SE-221 00 Lund, Sweden\\
$^{7}$ Institute for Computational Cosmology, Department of Physics, Durham University, South Road, Durham DH1 3LE, UK\\
$^{8}$ Institute of Astronomy, University of Cambridge, Madingley Road, Cambridge CB3 0HA, UK\\
$^{9}$ NSF NOIRLab, 950 N. Cherry Ave., Tucson, AZ 85719, USA\\
$^{10}$ Kapteyn Astronomical Institute, University of Groningen, P.O.Box 880, 9700 AV Groningen, The Netherlands\\
$^{11}$ Department of Astronomy \& Astrophysics, University of Toronto, Toronto, ON M5S 3H4, Canada\\
$^{12}$ Dunlap Institute for Astronomy \& Astrophysics, University of Toronto, Toronto, ON M5S 3H4, Canada\\
$^{13}$ Lawrence Berkeley National Laboratory, 1 Cyclotron Road, Berkeley, CA 94720, USA\\
$^{14}$ Department of Physics, Boston University, 590 Commonwealth Avenue, Boston, MA 02215 USA\\
$^{15}$ IRFU, CEA, Universit\'{e} Paris-Saclay, F-91191 Gif-sur-Yvette, France\\
$^{16}$ University of Michigan, 500 S. State Street, Ann Arbor, MI 48109, USA\\
$^{17}$ Dipartimento di Fisica ``Aldo Pontremoli'', Universit\`a degli Studi di Milano, Via Celoria 16, I-20133 Milano, Italy\\
$^{18}$ INAF-Osservatorio Astronomico di Brera, Via Brera 28, 20122 Milano, Italy\\
$^{19}$ Department of Physics \& Astronomy, University College London, Gower Street, London, WC1E 6BT, UK\\
$^{20}$ Institute of Cosmology and Gravitation, University of Portsmouth, Dennis Sciama Building, Portsmouth, PO1 3FX, UK\\
$^{21}$ Departamento de Astrof\'{\i}sica, Universidad de La Laguna (ULL), E-38206, La Laguna, Tenerife, Spain\\
$^{22}$ Instituto de Astrof\'{\i}sica de Canarias, C/ V\'{\i}a L\'{a}ctea, s/n, E-38205 La Laguna, Tenerife, Spain\\
$^{23}$ Institute of Astronomy and Department of Physics, National Tsing Hua University, 101 Kuang-Fu Rd. Sec. 2, Hsinchu 30013, Taiwan\\
$^{24}$ Instituto de F\'{\i}sica, Universidad Nacional Aut\'{o}noma de M\'{e}xico,  Circuito de la Investigaci\'{o}n Cient\'{\i}fica, Ciudad Universitaria, Cd. de M\'{e}xico  C.~P.~04510,  M\'{e}xico\\
$^{25}$ Departamento de F\'isica, Universidad de los Andes, Cra. 1 No. 18A-10, Edificio Ip, CP 111711, Bogot\'a, Colombia\\
$^{26}$ Observatorio Astron\'omico, Universidad de los Andes, Cra. 1 No. 18A-10, Edificio H, CP 111711 Bogot\'a, Colombia\\
$^{27}$ Institut d'Estudis Espacials de Catalunya (IEEC), c/ Esteve Terradas 1, Edifici RDIT, Campus PMT-UPC, 08860 Castelldefels, Spain\\
$^{28}$ Institute of Space Sciences, ICE-CSIC, Campus UAB, Carrer de Can Magrans s/n, 08913 Bellaterra, Barcelona, Spain\\
$^{29}$ Fermi National Accelerator Laboratory, PO Box 500, Batavia, IL 60510, USA\\
$^{30}$ Department of Physics, The University of Texas at Dallas, 800 W. Campbell Rd., Richardson, TX 75080, USA\\
$^{31}$ Sorbonne Universit\'{e}, CNRS/IN2P3, Laboratoire de Physique Nucl\'{e}aire et de Hautes Energies (LPNHE), FR-75005 Paris, France\\
$^{32}$ Departament de F\'{i}sica, Serra H\'{u}nter, Universitat Aut\`{o}noma de Barcelona, 08193 Bellaterra (Barcelona), Spain\\
$^{33}$ Institut de F\'{i}sica d'Altes Energies (IFAE), The Barcelona Institute of Science and Technology, Edifici Cn, Campus UAB, 08193 Bellaterra (Barcelona), Spain\\
$^{34}$ Instituci\'{o} Catalana de Recerca i Estudis Avan\c{c}ats, Passeig de Llu\'{\i}s Companys, 23, 08010 Barcelona, Spain\\
$^{35}$ Instituto de Estudios Astrof\'isicos, Facultad de Ingenier\'ia y Ciencias, Universidad Diego Portales, Av. Ej\'ercito Libertador 441, Santiago, Chile\\
$^{36}$ Department of Physics and Astronomy, University of Waterloo, 200 University Ave W, Waterloo, ON N2L 3G1, Canada\\
$^{37}$ Perimeter Institute for Theoretical Physics, 31 Caroline St. North, Waterloo, ON N2L 2Y5, Canada\\
$^{38}$ Waterloo Centre for Astrophysics, University of Waterloo, 200 University Ave W, Waterloo, ON N2L 3G1, Canada\\
$^{39}$ Instituto de Astrof\'{i}sica de Andaluc\'{i}a (CSIC), Glorieta de la Astronom\'{i}a, s/n, E-18008 Granada, Spain\\
$^{40}$ Departament de F\'isica, EEBE, Universitat Polit\`ecnica de Catalunya, c/Eduard Maristany 10, 08930 Barcelona, Spain\\
$^{41}$ Universit\'{e} Clermont-Auvergne, CNRS, LPCA, 63000 Clermont-Ferrand, France\\
$^{42}$ Department of Physics and Astronomy, Sejong University, 209 Neungdong-ro, Gwangjin-gu, Seoul 05006, Republic of Korea\\
$^{43}$ Queensland University of Technology,  School of Chemistry \& Physics, George St, Brisbane 4001, Australia\\
$^{44}$ Abastumani Astrophysical Observatory, Tbilisi, GE-0179, Georgia\\
$^{45}$ Department of Physics, Kansas State University, 116 Cardwell Hall, Manhattan, KS 66506, USA\\
$^{46}$ CIEMAT, Avenida Complutense 40, E-28040 Madrid, Spain\\
$^{47}$ Max Planck Institute for Extraterrestrial Physics, Gie\ss enbachstra\ss e 1, 85748 Garching, Germany\\
$^{48}$ Department of Physics, University of Michigan, 450 Church Street, Ann Arbor, MI 48109, USA\\
$^{49}$ Department of Astronomy, School of Physics and Astronomy, Shanghai Jiao Tong University, Shanghai 200240, China\\

\end{appendix}

\end{document}